\documentclass{article} 
\usepackage{iclr2027_conference,times}

\usepackage{amsmath,amsfonts,bm}

\def\eqref#1{equation~\ref{#1}}

\def\1{\bm{1}}

\DeclareMathAlphabet{\mathsfit}{\encodingdefault}{\sfdefault}{m}{sl}
\SetMathAlphabet{\mathsfit}{bold}{\encodingdefault}{\sfdefault}{bx}{n}

\usepackage{booktabs}
\usepackage{tikz}
\usepackage{tcolorbox}
\definecolor{njupurple}{HTML}{630460}
\definecolor{actionRead}{HTML}{3568a8}
\definecolor{actionWrite}{HTML}{dc785e}
\definecolor{actionProbe}{HTML}{625678}
\definecolor{actionVerify}{HTML}{16827a}
\definecolor{actionExecute}{HTML}{82bd67}
\definecolor{actionAuxiliary}{HTML}{c5c7c9}
\DeclareRobustCommand{\actionlabel}[1]{\mbox{\textcolor{action#1}{\rule[0.05em]{0.6em}{0.6em}}\hspace{0.2em}#1}}
  \definecolor{effortborder}{HTML}{CAB5F1}
  \definecolor{effortfill}{HTML}{F2ECFF}
  \definecolor{efforttext}{HTML}{7954AA}
  \newcommand{\effortbadge}[1]{\tikz[baseline=(badge.base)]{%
    \node[draw=effortborder,fill=effortfill,text=efforttext,
      rounded corners=1.6pt,line width=.25pt,inner xsep=2pt,inner ysep=.65pt,
      font=\sffamily\bfseries\fontsize{5.4}{6}\selectfont] (badge) {#1};}}
\colorlet{reportblue}{black}
\DeclareRobustCommand{\reportchange}[1]{\textcolor{reportblue}{#1}}
\AtBeginDocument{\pdfstringdefDisableCommands{\def\reportchange#1{#1}}}
\definecolor{abstractwash}{HTML}{F8F4FB}
\definecolor{abstractborder}{HTML}{DCCFE7}
\definecolor{techreportmuted}{HTML}{6A6070}
\usepackage{array}
\usepackage{colortbl}
\usepackage{pifont}
\usepackage{amssymb}
\usepackage{graphicx}
\usepackage[hypcap=false]{caption}
\usepackage{xcolor}
\usepackage{listings}
\usepackage{float}
\usepackage{algorithm}
\usepackage{algorithmic}
\usepackage{tabularx}
\usepackage{longtable}
\usepackage{multirow}
\usepackage{wrapfig}
\usepackage{wrapstuff}
\usepackage{needspace}
\usepackage{hyperref}
\usepackage{url}

\definecolor{promptbackground}{RGB}{247,248,250}
\definecolor{promptframe}{RGB}{190,196,205}
\definecolor{prompttext}{RGB}{35,39,47}
\definecolor{benchmarkcheck}{RGB}{38,126,82}
\definecolor{benchmarkcross}{RGB}{181,65,56}
\definecolor{benchmarkpartial}{RGB}{100,105,112}
\definecolor{benchmarkhighlight}{RGB}{242,236,250}
\newcommand{\modelicon}[1]{\raisebox{-0.2\height}{\includegraphics[width=1.25em,height=1.25em,keepaspectratio]{figures/model-icons/#1.png}}\hspace{0.4em}}
\newcommand{\languageicon}[1]{\raisebox{-0.15\height}{\includegraphics[width=0.9em,height=0.9em,keepaspectratio]{figures/language-icons/#1.pdf}}\hspace{0.25em}}

\newcommand{\benchmarkcheckmark}{\textcolor{benchmarkcheck}{\ding{51}}}
\newcommand{\benchmarkcrossmark}{\textcolor{benchmarkcross}{\ding{55}}}
\newcommand{\benchmarkpartialmark}{\textcolor{benchmarkpartial}{$\triangle$}}
\lstdefinestyle{taskprompt}{
  basicstyle=\ttfamily\scriptsize\color{prompttext},
  backgroundcolor=\color{promptbackground},
  frame=single,
  rulecolor=\color{promptframe},
  framesep=6pt,
  xleftmargin=4pt,
  xrightmargin=4pt,
  breaklines=true,
  breakatwhitespace=false,
  columns=fullflexible,
  keepspaces=true,
  showstringspaces=false,
  aboveskip=8pt,
  belowskip=8pt
}

\lstdefinestyle{crosslayertest}{
  basicstyle=\ttfamily\scriptsize,
  breaklines=true,
  columns=fullflexible,
  showstringspaces=false,
  frame=single,
  framerule=0.4pt,
  rulecolor=\color{black!25},
  backgroundcolor=\color{black!2},
  xleftmargin=0.5em,
  framexleftmargin=0.5em,
  aboveskip=0.8em,
  belowskip=0.8em,
  captionpos=b
}

\newcommand{\techreportcodeurl}{https://github.com/NJUNLP/webProgramBench}

\newcommand{\techreportleaderboardurl}{https://webprogrambench.com/}
\newcommand{\techreportdate}{2026-12-28}

\newcommand{\techreportlink}[3]{%
  \raisebox{-3pt}[7.7pt][1.8pt]{\includegraphics[height=12.5pt]{figure-sources/firstpage/icons/#1.pdf}}\hspace{3pt}%
  \textbf{#2}\space%
  \edef\techreporttarget{#3}%
  \textcolor{reportlinkblue}{\ifx\techreporttarget\empty https://example.com/webprogrambench/#1\else\href{#3}{\underline{#3}}\fi}}

\title{\texorpdfstring{\textnormal{webProgramBench}}{webProgramBench}: Can Coding Agents Reconstruct Live Applications from Scratch via Black-Box Interaction?}
\author{%
{\fontsize{10}{13}\selectfont
\mbox{Xuanwang Zhang\textsuperscript{1,2,*}, Yuteng Han\textsuperscript{1,2,*}, Xinyu Liu\textsuperscript{1,2,*}, Junze Zhu\textsuperscript{1,2}, Kaiyuan Peng\textsuperscript{1,2}, Yumeng Zhang\textsuperscript{1,2}}\\
\mbox{Kunze Meng\textsuperscript{1,2}, Yanquan Chen\textsuperscript{1,2}, Mingyu Pei\textsuperscript{1,2}, Zheng Ma\textsuperscript{3}, Lewei Lu\textsuperscript{3}, Zhen Wu\textsuperscript{1,2,\textdagger}, Xinyu Dai\textsuperscript{1,2}}\endgraf}
\vspace{3pt}
{\fontsize{10}{11.5}\selectfont
\textsuperscript{1}National Key Laboratory for Novel Software Technology, Nanjing University, China\\
\textsuperscript{2}School of Artificial Intelligence, Nanjing University, China\qquad\textsuperscript{3}SenseTime\\[1pt]
\textsuperscript{*}Equal contribution\qquad\textsuperscript{\textdagger}Corresponding author\endgraf}
}
\definecolor{reportlinkblue}{HTML}{0054D6}
\newcommand{\abstractlinks}{%
\vspace{1pt}
{\fontfamily{phv}\fontsize{9}{13}\selectfont\centering\parskip=0pt\hypersetup{hidelinks}\color[HTML]{36383D}%
\raisebox{-2pt}{\includegraphics[height=11pt]{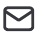}}\hspace{4pt}%
{\normalfont\fontsize{10}{11.5}\selectfont\textcolor{black}{%
\href{mailto:wuz@nju.edu.cn}{wuz@nju.edu.cn}\quad
\href{mailto:zhangxuanwang@smail.nju.edu.cn}{zhangxuanwang@smail.nju.edu.cn}}}\par
\vspace{8pt}
\techreportlink{code}{Code}{\techreportcodeurl}\qquad%
\techreportlink{leaderboard}{Leaderboard}{\techreportleaderboardurl}\par}}

\newcommand{\techreportheadertitle}{%
  {\normalfont\fontsize{8.5pt}{10pt}\selectfont
  webProgramBench: Can Coding Agents Reconstruct Live Applications from Scratch via Black-Box Interaction?\strut}%
}

\newlength{\techreportnormalheadheight}
\newlength{\techreportnormaltextheight}
\newlength{\techreportnormaltopmargin}
\newlength{\techreportnormalheadsep}
\AddToHookNext{shipout/after}{%
  \global\topmargin=\techreportnormaltopmargin\relax
  \global\headsep=\techreportnormalheadsep\relax
  \global\headheight=\techreportnormalheadheight\relax
  \global\textheight=\techreportnormaltextheight\relax
}
\fancypagestyle{techreportfirstpage}{%
  \fancyhf{}%
  \fancyhead[L]{%
    \parbox[b]{\textwidth}{%
      \includegraphics[height=26pt]{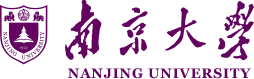}%
      \hspace{10pt}%
      \raisebox{2pt}{\includegraphics[height=21pt]{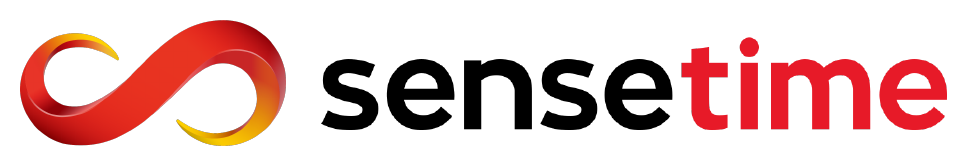}}%
      \hfill\raisebox{3pt}{\fontfamily{phv}\fontsize{10}{12}\selectfont\color{techreportmuted}%
        \techreportdate}%
    }%
  }%
  \fancyfoot[C]{\thepage}%
  \renewcommand{\headrulewidth}{0.8pt}%
  \renewcommand{\headrule}{{\color{njupurple}\hrule width\headwidth height\headrulewidth\vskip-\headrulewidth}}%
}

\iclrfinalcopy
\makeatletter
\renewcommand{\@maketitle}{\vbox{\hsize\textwidth\centering\parskip=0pt
  \includegraphics[width=\textwidth]{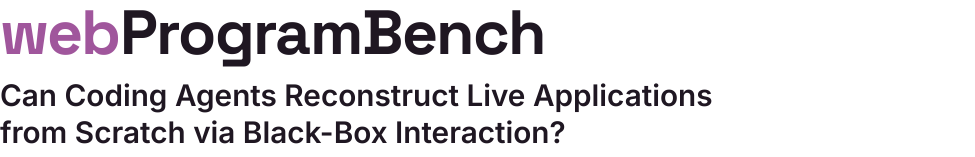}\par
  \@author\abstractlinks}}
\makeatother
\renewenvironment{abstract}{%
  \par\vspace{7pt}
  \begin{tcolorbox}[colback=abstractwash,colframe=abstractborder,arc=10pt,
    boxrule=.8pt,boxsep=0pt,left=10pt,right=10pt,top=6pt,bottom=8pt,
    before skip=0pt,after skip=0pt]
  \normalfont\normalsize
  {\centering\large\bfseries\color{njupurple} Abstract\par}\vspace{2pt}
  \noindent\ignorespaces
}{\par\end{tcolorbox}}

\definecolor{Easy}{HTML}{196847}
\definecolor{Medium}{HTML}{346497}
\definecolor{Hard}{HTML}{70419A}
\newcommand{\difficultybadge}[1]{\tikz[baseline=(tag.base)]{\node[rounded corners=2pt,inner xsep=2pt,inner ysep=1pt,minimum width=32pt,fill=#1!11!white,text=#1,font=\sffamily\bfseries\scriptsize] (tag) {#1};}}
\newcommand{\difficultycountbadge}[2]{\tikz[baseline=(tag.base)]{\node[rounded corners=2pt,inner xsep=2pt,inner ysep=1pt,minimum width=32pt,fill=#1!11!white,text=#1,font=\sffamily\bfseries\scriptsize] (tag) {#1~(#2)};}}
\begin{document}
\raggedbottom

\maketitle
\fancyhead{}\chead{\techreportheadertitle}
\thispagestyle{techreportfirstpage}
\hypersetup{pdftitle={webProgramBench: Can Coding Agents Reconstruct Live Applications from Scratch via Black-Box Interaction?}, pdfauthor={Xuanwang Zhang, Yuteng Han, Xinyu Liu, Junze Zhu, Kaiyuan Peng, Yumeng Zhang, Kunze Meng, Yanquan Chen, Mingyu Pei, Zheng Ma, Lewei Lu, Zhen Wu, Xinyu Dai}, pdfsubject={Technical Report}}

\begin{abstract}
Coding agents have recently achieved substantial progress in fixing bugs and implementing features within existing repositories, yet building complete real-world applications from scratch remains an open challenge. Existing software-development benchmarks assess only partial aspects of this capability through requirement-driven generation and screenshot-based interface cloning. Their evaluations emphasize visual similarity, selected functional checks, or model-based judgments, leaving room for shortcut solutions that pass evaluation.
To address these limitations, we introduce webProgramBench, the first execution-based benchmark for evaluating whether LLMs can reconstruct real-world live applications from scratch through black-box interaction. webProgramBench requires agents to actively explore a live reference application and reconstruct its behavior in a deployable implementation, without access to its source code.
To evaluate task performance, we introduce a novel cross-layer protocol that jointly verifies interface, service, and persistence behavior, preventing frontend-only mocks from passing. 
The benchmark comprises \reportchange{40} real-world applications spanning \reportchange{six} domains, with reference implementations totaling \reportchange{18,510,582} lines of code.
To scale this evaluation, our fully automated pipeline generates \reportchange{14,302} verified executable tests with \reportchange{526,229} assertions.
Our experiments across five leading LLMs show that frontier LLMs remain far from complete real-world application reconstruction. \reportchange{None of the five models reaches the 95\% test pass rate required for near-complete reconstruction on any application.} Together, these results establish webProgramBench as a rigorous benchmark for measuring LLM capabilities in autonomous, closed-loop software engineering.
\end{abstract}

\enlargethispage{14pt}
\begin{center}
  \includegraphics[width=\linewidth]{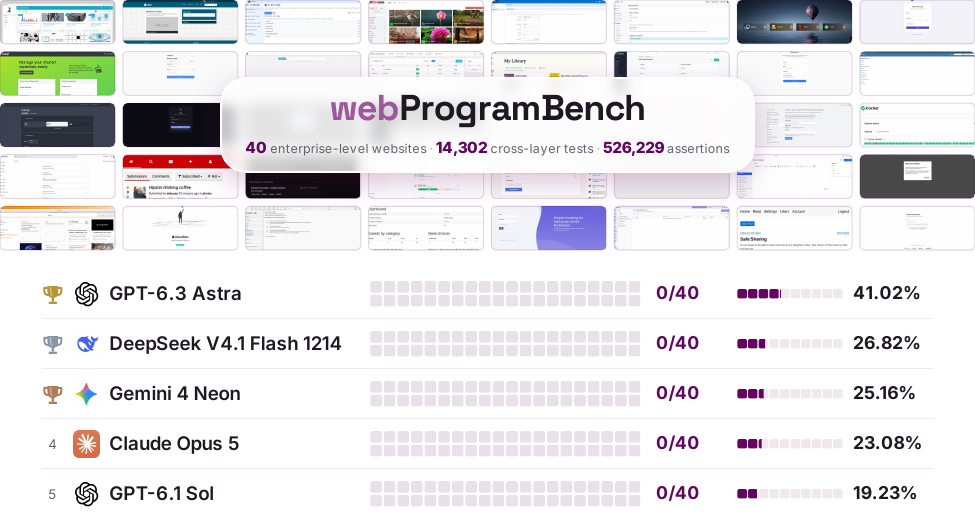}
  \captionsetup{skip=5pt}
  \captionof{figure}{\reportchange{Almost-Solved counts (left) and cross-layer test pass rates (right). Purple squares indicate a pass rate of at least 95\%. No model reached this threshold on any application.}}
  \label{fig:homepage-results}
\end{center}

\section{Introduction}
Reconstructing real-world software and games from scratch has become a common way for the community to rapidly assess newly released models' capabilities in long-horizon software engineering. However, these assessments remain largely informal, relying on demonstrations and subjective judgments that allow superficial replicas to be mistaken for functionally equivalent systems. Yet no prior work has established a scientifically grounded evaluation framework for this reconstruction setting, with a formal task definition, objective criteria for behavioral equivalence, and reproducible evaluation procedures.

An experienced engineer can investigate unfamiliar software through interaction, infer its underlying logic, and devise an architecture capable of reproducing its behavior without access to the original source code. This ability reflects system-level understanding that connects observable behavior to an independently functioning implementation. \textbf{Can coding agents acquire this depth of understanding through black-box interaction and reconstruct a behaviorally equivalent system from scratch?}

Earlier coding-agent benchmarks primarily framed software engineering as bounded repair or feature-development tasks within established repositories~\citep{jimenez2024swebench,miserendino2025swelancer}.
Recent benchmarks have begun to move beyond localized modification by asking agents to construct entire libraries or repositories, starting from scaffolded or empty workspaces~\citep{zhao2025commit0,ding2026nlrepobench}. However, these benchmarks often provide detailed repository layouts, function and class signatures, and preconfigured runtime environments. Such scaffolding predetermines foundational engineering choices, thereby limiting the assessment of agents’ ability to design architectures, decompose systems into coherent modules, and configure and manage runtime environments.
A parallel line of work evaluates website generation from natural-language requirements and screenshots~\citep{si2025design2code,chen2026ui2app}. However, this line of work remains limited in both task definition and evaluation. At the task level, static screenshots convey visual appearance but cannot specify state-dependent behavior, and a small set of screenshots captures only a narrow slice of the reference application’s behavior. These benchmarks also typically prescribe the technology stack and runtime environment, leaving agents’ ability to select technology stacks and configure and operate runtime environments outside evaluation~\citep{lu2026fullstackagent}.

\begin{figure}[t!]
  \centering
  \includegraphics[width=\linewidth]{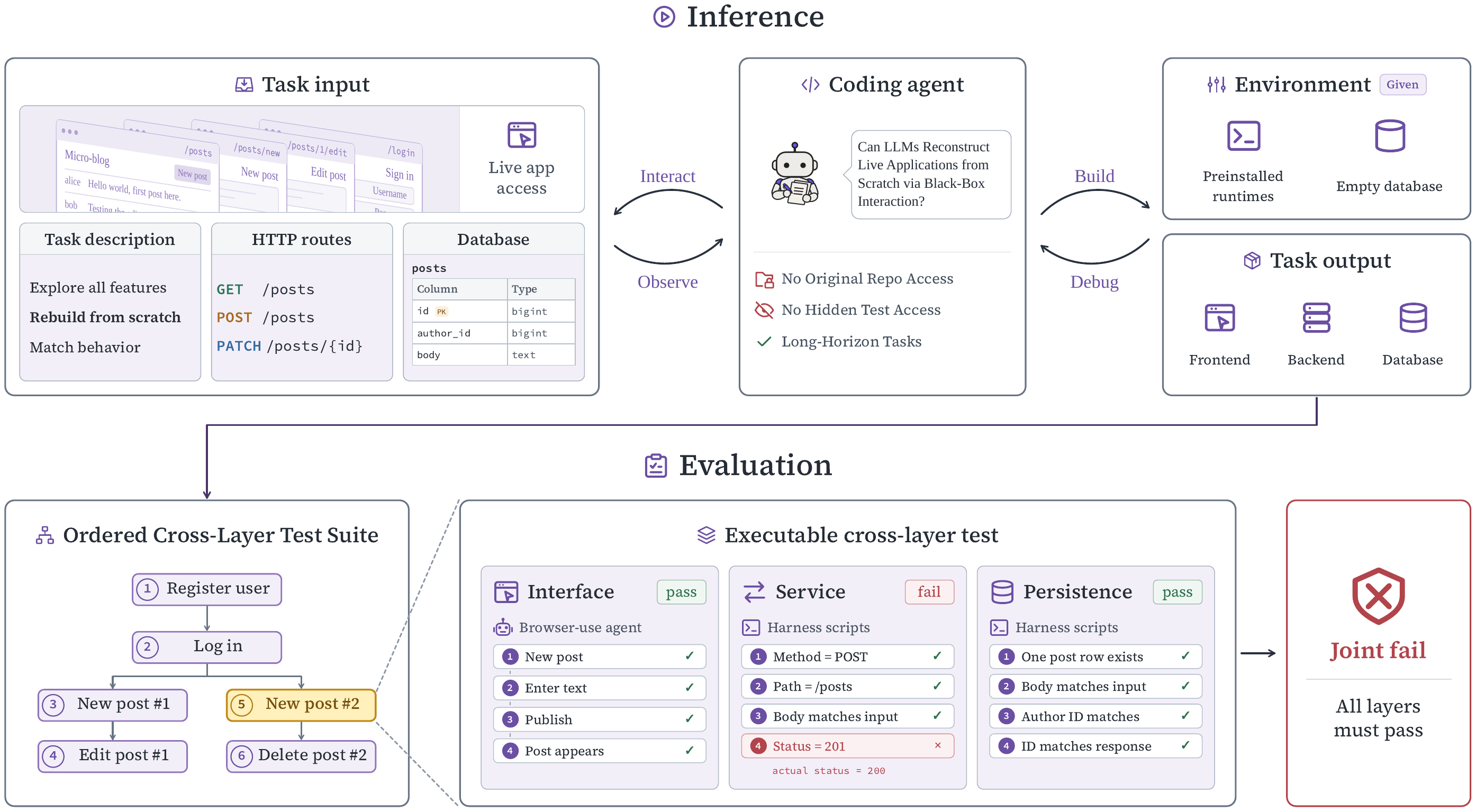}
  \caption{Overview of webProgramBench. Given access to a live reference application and endpoint and database contracts, a coding agent explores the reference behavior and reconstructs a deployable full-stack application from scratch within an isolated implementation workspace.  Hidden ordered tests evaluate behavioral equivalence across the interface, service, and persistence layers.}  \label{fig:webprogrambench-overview}
\end{figure}

At the evaluation level, these benchmarks often rely on human-authored functional tests executed by GUI agents and scored by model judges, making this human-in-the-loop process difficult to scale~\citep{desai2026swemarathon,he2026visionweb}.
More fundamentally, these evaluations report functional success on predefined tests but provide no behavioral coverage metric for assessing test-suite adequacy~\citep{jain2025testgeneval}. Consequently, a generated website may satisfy the benchmark while remaining a partial demonstration rather than a production-ready system~\citep{bian2025donotknowuntilclick}.

To address these limitations, we introduce webProgramBench, the first benchmark to require coding agents to reconstruct production-scale applications from scratch through black-box interaction with live references.
Each task exposes a live reference application and its endpoint and database contracts while withholding the source code. Beyond these external contracts, the agent is required to independently make every engineering decision and handle every implementation detail. webProgramBench asks whether coding agents can infer the behavior of a production-scale application through black-box interaction and independently engineer a behaviorally equivalent system.

To answer this question, webProgramBench evaluates each reconstructed application using an ordered suite of executable cross-layer tests. Each test targets one endpoint behavior, triggers it through browser interaction, and jointly verifies its effects across the interface, service, and persistence layers. This strict cross-layer verification prevents shortcut solutions that reproduce only a superficial subset of the required behavior from passing while leaving the concrete implementation unconstrained. Moreover, our executable cross-layer tests provide fine-grained evidence of behavioral equivalence rather than only a terminal result. 
Unlike prior benchmarks that rely on expert annotation, webProgramBench automatically constructs test suites in four phases. Coding agents first identify endpoint behaviors and their dependencies, then plan stateful executions, synthesize executable cross-layer tests, and iteratively refine them against the live reference application. Together, these phases scale strict, high-coverage executable evaluation across diverse real-world websites.

We construct webProgramBench from \reportchange{40} real-world open-source websites spanning \reportchange{six} application domains, \reportchange{16} language categories, and \reportchange{18,510,582} lines of code. Across these websites, our automated pipeline generates \reportchange{14,302} executable cross-layer tests comprising \reportchange{526,229} fine-grained assertions across the interface, service, and persistence layers.

We conduct comprehensive experiments across five leading open-weight and proprietary LLMs. Our results demonstrate that frontier LLMs remain far from complete real-world application reconstruction, as even the best-performing LLM \reportchange{neither fully reconstructs a single application nor reaches the almost-solved threshold on any of the 40 real-world applications.}
More fundamentally, we find that current LLMs lack the compositional capability to integrate behavior both vertically across system layers and horizontally across state-dependent workflows. 
In summary, our primary contributions are as follows:

\begin{itemize}
    \item We introduce webProgramBench, the first benchmark to require coding agents to reconstruct production-scale stateful web applications from scratch by inferring behavior from live reference applications. This task establishes black-box behavioral reconstruction as a critical frontier for sustained, closed-loop software engineering agents.

    \item We introduce a novel executable cross-layer evaluation protocol that measures full-stack behavioral equivalence through joint interface, service, and persistence verification, preventing shortcut solutions. 
    \item We introduce a novel automated pipeline that generates and iteratively repairs executable tests through live execution feedback, producing high-coverage validated tests at scale without expert annotation.

    \item We conduct a comprehensive empirical evaluation of five leading open-weight and proprietary LLMs. Our results demonstrate that frontier LLMs remain far from complete real-world application reconstruction.
\end{itemize}

\section{Related Work}
\label{sec:related-work}

\noindent\textbf{Repository-level benchmarks.}
SWE-bench~\citep{jimenez2024swebench} established issue resolution in real-world repositories as a central evaluation setting for coding agents. Subsequent benchmarks broadened this setting through visual inputs~\citep{yang2025swebench}, multilingual repositories~\citep{zan2025multiswebench}, real-world freelance tasks~\citep{miserendino2025swelancer}, broader task coverage~\citep{xu2026swecompass}, and continuous software evolution~\citep{deng2026swemilestone}. However, even across longer development horizons, these benchmarks remain anchored to existing implementations and do not evaluate whether agents can autonomously implement and verify complete systems from scratch.

\noindent\textbf{Program and repository generation.}
Recent benchmarks move beyond localized patching toward long-horizon, holistic software construction. Some evaluate repository generation from textual specifications~\citep{zhao2025commit0,ding2026nlrepobench}, while others require agents to reproduce an existing implementation from either a compiled executable or an API specification~\citep{yang2026programbench,zhang2026repozero}.
webProgramBench advances this paradigm to real-world application reconstruction through interaction with a live GUI, bringing autonomous exploration, system design, implementation, and verification into a unified software-engineering task.

\noindent\textbf{Application development.}
Image-conditioned benchmarks have progressed from static webpage generation to interaction inference from coherent screenshot sets~\citep{si2025design2code,chen2026ui2app}. Beyond interface generation, recent benchmarks broaden the scope to interactive websites and full-stack systems~\citep{lu2026webgenbench,he2026visionweb,lu2026fullstackagent,desai2026swemarathon}. However, even when the resulting artifacts are executable, the target behavior is specified through screenshots or textual requirements rather than discovered from a running application. webProgramBench instead poses long-horizon reconstruction from a live reference application and applies strict, comprehensive verification that jointly evaluates behavior across the interface, service, and persistence layers.
Table~\ref{tab:benchmark-comparison} compares existing benchmarks across task definitions, implementation constraints, evaluation protocols, and test construction.

\begin{center}
\captionof{table}{Comparison with existing coding benchmarks across multiple dimensions. The Languages column counts the language categories represented in the reference implementations. \protect\benchmarkcheckmark\ under Unconstrained Implementation indicates that agents may freely choose the programming languages, frameworks, and system architecture. Backend Verification and DB Verification indicate whether a benchmark verifies service behavior and persistent database state. Joint Verification indicates whether the same execution jointly verifies interface outcomes, HTTP exchanges, and database effects. Fully Automated Test Construction indicates that test suites are generated, validated, and refined without human annotation or repair. \protect\benchmarkpartialmark\ denotes partial support or separate rather than joint verification. Anti-shortcut denotes an explicit evaluation mechanism that prevents solutions implementing only superficial interface behavior from passing. \textsuperscript{*} denotes the Product Clones subset of SWE-Marathon.}
\label{tab:benchmark-comparison}

\vspace{0.5em}
{\scriptsize\textbf{(a) Repository and Program Generation from Scratch}}

\vspace{0.35em}
\scriptsize
\setlength{\tabcolsep}{1.6pt}
\renewcommand{\arraystretch}{1.38}
{\renewcommand{\tabularxcolumn}[1]{m{#1}}
\begin{tabularx}{\linewidth}{@{}>{\raggedright\arraybackslash}m{2.12cm} >{\raggedright\arraybackslash}X >{\centering\arraybackslash}m{1.85cm} >{\centering\arraybackslash}m{1.20cm} >{\raggedright\arraybackslash}m{2.05cm} >{\raggedright\arraybackslash}m{2.10cm}@{}}
\toprule
\textbf{Benchmark} &
\textbf{Task Definition} &
\textbf{Unconstrained Implementation} &
\textbf{Languages} &
\textbf{Evaluation} &
\textbf{Test Construction} \\
\midrule
Commit0 &
Complete a Python library from an API specification and a partial repository &
\benchmarkcrossmark &
1 &
Executable\newline unit tests &
Repository-derived \\

NL2Repo-Bench &
Generate a complete Python library from a requirements document &
\benchmarkcrossmark &
1 &
Executable upstream tests &
Repository-derived \\

ProgramBench &
Reconstruct a program from documentation and black-box interaction with a reference executable &
\benchmarkcheckmark &
5 &
Executable behavioral I/O tests &
Reference-validated synthesis \\

\rowcolor{benchmarkhighlight}
webProgramBench &
Reconstruct a full stack app from contracts and black-box interaction with a live website &
\benchmarkcheckmark &
\textbf{\reportchange{16}} &
Executable cross-layer tests &
Reference-validated synthesis \\
\bottomrule
\end{tabularx}
}

\vspace{1.3em}
{\scriptsize\textbf{(b) Application Generation and Reconstruction from Scratch}}

\vspace{0.35em}
\scriptsize
\setlength{\tabcolsep}{1.6pt}
\renewcommand{\arraystretch}{1.38}
{\renewcommand{\tabularxcolumn}[1]{m{#1}}
\begin{tabularx}{\linewidth}{@{}>{\raggedright\arraybackslash}m{2.12cm} >{\raggedright\arraybackslash}X >{\centering\arraybackslash}m{0.72cm} >{\centering\arraybackslash}m{1.70cm} >{\centering\arraybackslash}m{0.92cm} >{\centering\arraybackslash}m{0.50cm} >{\centering\arraybackslash}m{0.58cm} >{\centering\arraybackslash}m{1.90cm} >{\centering\arraybackslash}m{0.94cm}@{}}
\toprule
\multirow{2}{*}[-1.0ex]{\textbf{Benchmark}} &
\multirow{2}{*}[-1.0ex]{\textbf{Task Definition}} &
\multirow{2}{*}[-1.0ex]{\shortstack{\textbf{Avg.}\\\textbf{Tests}}} &
\multirow{2}{*}[-1.0ex]{\shortstack{\textbf{Unconstrained}\\\textbf{Implementation}}} &
\multicolumn{3}{c}{\textbf{Verification}} &
\multirow{2}{*}[-1.0ex]{\shortstack{\textbf{Fully Automated}\\\textbf{Test Construction}}} &
\multirow{2}{*}[-1.0ex]{\shortstack{\textbf{Anti-}\\\textbf{shortcut}}} \\
\cmidrule(lr){5-7}
& & & &
\textbf{Backend} &
\textbf{DB} &
\textbf{Joint} &
& \\
\midrule
Vision2Web L3 &
Build a full stack website from screenshots, a PRD, and assets &
28.2 &
\benchmarkcheckmark &
\benchmarkcrossmark &
\benchmarkcrossmark &
\benchmarkcrossmark &
\benchmarkcrossmark &
\benchmarkcrossmark \\

FullStack-Agent &
Build a full stack website from natural-language requirements &
16.2 &
\benchmarkcrossmark &
\benchmarkcheckmark &
\benchmarkcheckmark &
\benchmarkpartialmark &
\benchmarkcrossmark &
\benchmarkcheckmark \\

UI2App &
Build an interactive frontend from screenshots &
-- &
\benchmarkcrossmark &
-- &
-- &
-- &
\benchmarkcrossmark &
\benchmarkcrossmark \\

SWE-Marathon$^{*}$ &
Build a product clone from a product specification &
16.6\textsuperscript{$\dagger$} &
\benchmarkcrossmark &
\benchmarkcheckmark &
\benchmarkpartialmark &
\benchmarkcrossmark &
\benchmarkcrossmark &
\benchmarkcheckmark \\

\rowcolor{benchmarkhighlight}
webProgramBench &
Reconstruct a full stack app from contracts and black-box interaction with a live website &
\textbf{\reportchange{357.6}} &
\benchmarkcheckmark &
\benchmarkcheckmark &
\benchmarkcheckmark &
\benchmarkcheckmark &
\benchmarkcheckmark &
\benchmarkcheckmark \\
\bottomrule
\end{tabularx}
}

\vspace{0.3em}
\parbox{\linewidth}{\scriptsize\raggedright
\textsuperscript{$\dagger$} The SWE-Marathon average follows the five Product Clone tasks reported in its paper, counting each separate UI/UX verifier once. For Slack Clone, we follow the five correctness gates and separate UI/UX verifier in the \href{https://github.com/abundant-ai/swe-marathon}{released code}.
}

\end{center}

\section{\texorpdfstring{\textnormal{webProgramBench}}{webProgramBench}}

\subsection{Task Formulation}

As shown in Figure~\ref{fig:webprogrambench-overview}, given access to a live reference website, a concise task description, and endpoint and database contracts, a coding agent must build a deployable full-stack application from scratch within an isolated implementation workspace to reproduce the functional behavior of the reference website. 
The contracts expose only the minimum structural information needed for executable evaluation: required HTTP methods and paths, together with database table and column names, data types, and primary keys. The reference application’s source code and database remain inaccessible. The complete task prompt is provided in Appendix~\ref{app:task-prompt}.

Our evaluation targets behavioral equivalence between the candidate and reference applications. Given matched initial states, semantically equivalent user actions should produce equivalent functional interface outcomes, HTTP exchanges, and persistent database effects. To enable rigorous and reproducible evaluation, we introduce executable cross-layer tests. Each test exercises one endpoint behavior through browser interaction and jointly verifies its effects across the interface, service, and persistence layers. Each reference website is paired with an ordered suite of such tests designed to cover its endpoint behaviors and state-dependent workflows. 
The entire test suite remains hidden from the agent throughout task execution.
\subsection{Benchmark Construction}

\noindent\textbf{Automated Task Construction.}
Given a selected reference repository, a coding agent uses framework-specific tools to extract the endpoint metadata and database schema of the reference application.
The coding agent then converts the extracted metadata into sanitized endpoint and database contracts. These contracts expose the structural constraints required for reconstruction while withholding the reference implementation. 
After sanitization, webProgramBench packages the contracts with a concise task description and the required account credentials into a complete task, whose full specification is provided in Appendix~\ref{app:task-prompt}.
The extracted endpoint metadata and database schema are also reused as the structural basis for subsequent behavior analysis and executable evaluation.

\noindent\textbf{Executable Cross-Layer Test Suites.}
webProgramBench evaluates each reconstructed application using an ordered sequence of cross-layer tests. The ordering preserves the identities, resources, and persistent state required by subsequent tests. 
Each executable test targets an endpoint behavior, triggers it through browser interaction, and jointly verifies its effects across three layers:
\textit{1) Interface layer.}
We formulate interface verification as a step-wise agentic procedure composed of ordered semantic browser interactions and observable functional checks. At evaluation time, a GUI-agent verifier executes the ordered procedure and records the outcome of each step. Unlike a goal-driven protocol that provides only a terminal judgment and may accept unintended paths to the same outcome, step-wise verification constrains the intended workflow, yields fine-grained evidence of functional correctness, and improves evaluation reproducibility. Moreover, the semantic step specification decouples verification from implementation-specific test code, allowing the same procedure to evaluate different frontend implementations.
\textit{2) Service layer.}
For service-layer evaluation, we define the HTTP exchange induced by each browser interaction as the observable boundary of backend behavior. Service-layer assertions jointly verify the request and response, evaluating endpoint-level input-output equivalence without constraining the internal implementation of the reconstructed application. Request assertions cover the method, path, query parameters, and body, while response assertions cover the status, headers, and body. This protocol-level abstraction supports uniform evaluation across diverse endpoint behaviors, from conventional form submissions and structured API calls to binary file uploads and downloads.
\textit{3) Persistence layer.}
The persistence-layer assertions verify the database state produced by the same UI interaction. Specifically, the assertions verify not only whether records are created, updated, or deleted, but also whether relevant column values and relations to other records match the expected state.
Together, the executable assertions across all three layers form a joint behavioral oracle. 
The evaluation harness executes each test and records the outcome of every assertion. Each assertion returns \texttt{passed}, \texttt{failed}, or \texttt{skipped}. When an earlier failure makes a dependent property unevaluable, the corresponding assertion is marked as \texttt{skipped} rather than \texttt{failed}, avoiding cascaded failures from a single root cause. A cross-layer test passes only when all required assertions pass. This joint pass criterion prevents a candidate application from passing by reproducing visible interface behavior without implementing the corresponding service or persistence logic.

\noindent\textbf{Automated Test-Suite Construction.}
To construct ordered cross-layer test suites at scale without expert-authored tests, webProgramBench uses a fully automated four-phase pipeline. Each phase transforms the output of the preceding phase into the input required by the next:
\textit{1) Static analysis.}
For each reference repository, a coding agent analyzes the extracted endpoint metadata, database schema, and reference implementation to identify endpoint behaviors and the persistent resources they provide and require. Each endpoint behavior forms one node in a behavior-dependency graph, while each directed edge encodes a prerequisite relation between two behaviors. A topological sort of this graph produces the initial behavior order used in the next phase.
\textit{2) Stateful execution planning.}
Following the initial behavior order, a coding agent traverses the behavior-dependency graph and instantiates each endpoint behavior as one or more concrete test executions. If the preceding executions do not establish the application state required by a target behavior, the coding agent inserts the necessary provider executions before that target. The resulting prerequisite relations determine the final execution order of the complete test suite.
\textit{3) Cross-layer test synthesis.}
Following the final execution order, a coding agent constructs one executable cross-layer test for each concrete execution. The resulting tests form an initial executable cross-layer test suite that has not yet been validated against the reference application.
\textit{4) Reference-grounded iterative refinement.}
The evaluation harness executes the initial suite against the reference application and records assertion-level evidence for every test. A coding agent uses this evidence to diagnose and repair failing tests, after which the reference state is reset and the refined suite is executed again. After each round, validated execution coverage measures the fraction of planned executions that pass reference validation. \reportchange{Our standard protocol requires at least three refinement rounds and at least 70\% validated execution coverage. We continue refinement on selected websites to measure further gains,} and only validated executions enter the final benchmark.
Appendix~\ref{app:test-suite-construction} provides formal definitions and implementation details, while Algorithm~\ref{alg:webprogrambench-construction} formalizes the complete end-to-end construction procedure.

\subsection{Source Leakage Prevention with Internet Access}
\label{sec:source-leakage-prevention}
webProgramBench preserves Internet access to reflect realistic software development and allow agents to obtain dependencies, documentation, and external assets. However, this access creates a direct shortcut because agents may retrieve the reference source code instead of reconstructing the application. To address this risk, webProgramBench introduces an anti-cheating system whose Deep Research Agent discovers public repositories and source distributions associated with each task. During model inference, the resulting task-specific blocklist denies and logs requests to these sources while preserving access to unrelated Internet resources. The system therefore performs large-scale deep research to identify and block a broad range of source-retrieval paths, making source-code retrieval an impractical form of benchmark hacking compared with implementing the task directly. The Deep Research Agent configuration is provided in Appendix~\ref{app:experimental-details}.

\begin{figure}[H]
  \vspace{-0.4\baselineskip}
  \centering
  \includegraphics[width=\linewidth]{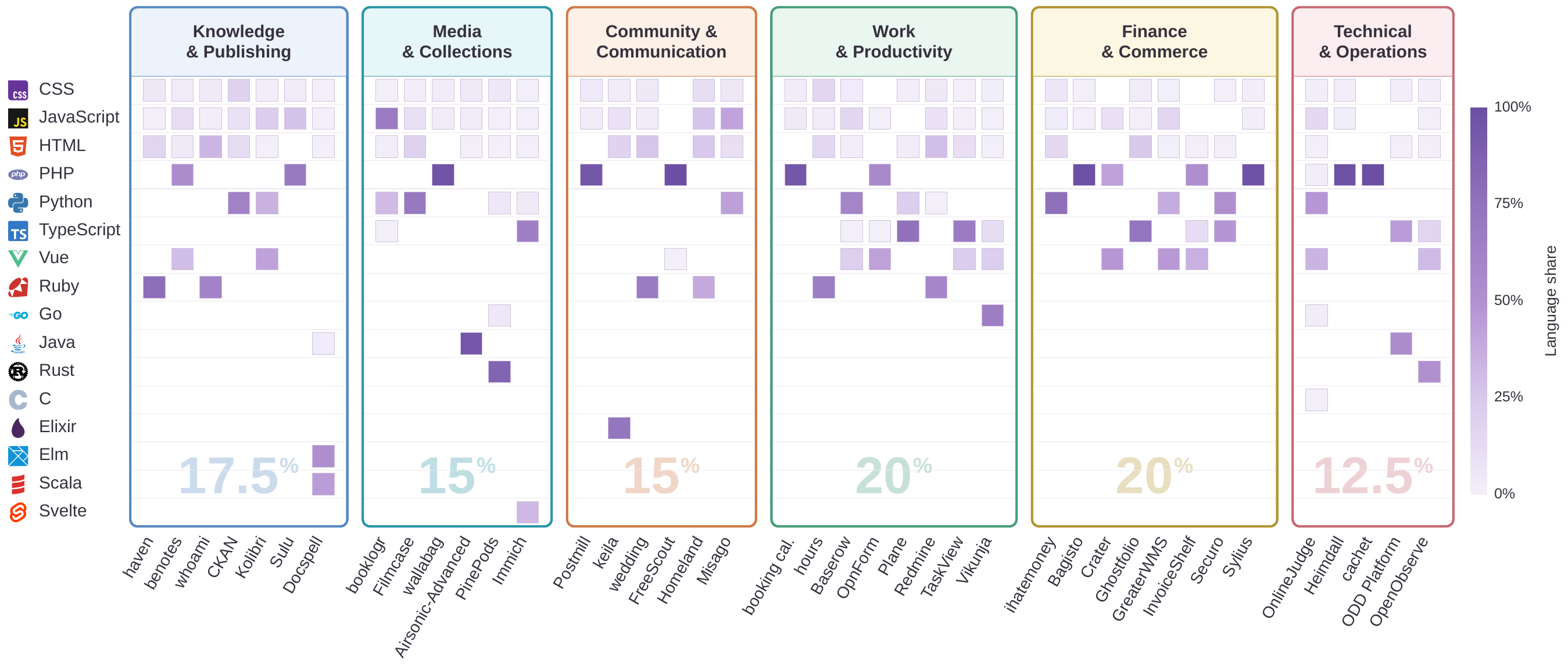}
  \caption{Distribution of \reportchange{16} language categories and \reportchange{six} application domains.}
  \label{fig:primary-language-distribution}
  \vspace{-0.5\baselineskip}
\end{figure}

\subsection{Benchmark Composition}

\noindent\leavevmode
\begin{wraptable}{r}{0.44\linewidth}
  \centering
  \captionsetup{skip=5pt}
  \caption{Cross-layer test-suite statistics.}
  \label{tab:test-suite-statistics}
  \small
  \setlength{\tabcolsep}{3pt}
  \renewcommand{\arraystretch}{1.08}
  \begin{tabular*}{\linewidth}{@{\extracolsep{\fill}}lr@{}}
    \toprule
    \textbf{Statistic} & \textbf{Value} \\
    \midrule
    Validated tests & \reportchange{14{,}302} \\
    Validated tests / website & \reportchange{357.6} \\
    Required assertions & \reportchange{526{,}229} \\
    Assertions / website & \reportchange{13{,}155.7} \\
    \bottomrule
  \end{tabular*}
\end{wraptable}
webProgramBench comprises \reportchange{40} reconstruction tasks drawn from real-world open-source websites. We select stable releases that support reliable deployment, reset, and contract extraction. Each website provides observable browser workflows backed by server logic and persistent state. As shown in Figure~\ref{fig:primary-language-distribution}, the selected websites span \reportchange{six} application domains and \reportchange{16} language categories. Overall, webProgramBench covers \reportchange{18,510,582} lines of code across its \reportchange{40} applications. The accompanying task-specific blocklists contain \reportchange{284,390} source-related URL prefixes across these applications. This breadth and scale require agents to reconstruct substantial and heterogeneous software systems rather than isolated interfaces or small application fragments.
The final benchmark contains \reportchange{14,302} executable cross-layer tests. The benchmark averages \reportchange{357.6} tests per website, with counts ranging from \reportchange{13 to 1,017}, as summarized in Table~\ref{tab:test-suite-statistics}. At a finer granularity, webProgramBench enforces \reportchange{526,229} assertions, including \reportchange{86,594} interface, \reportchange{273,876} service, and \reportchange{165,759} persistence assertions. Together, the resulting test suites provide a broad and strictly validated executable evaluation.
\reportchange{We will release the evaluation environments for all 40 websites and the test suites for 20 of them. To reduce the risk of test leakage and reward hacking, we will keep the remaining 20 test suites private in this release.}

\section{Experiments}

\subsection{Experimental Setup}
\label{sec:experimental-setup}

\reportchange{We evaluate five leading models:} \reportchange{GPT-6.1 Sol, GPT-6.3 Astra, Claude Opus 5, Gemini~4 Neon, and DeepSeek V4.1 Flash 1214}. To isolate underlying model capabilities, we use mini-swe-agent, a deliberately minimal harness without model-specific prompting. The harness is equipped with Chrome DevTools MCP\footnote{\url{https://github.com/ChromeDevTools/chrome-devtools-mcp/}} for interacting with and debugging both the live reference application and its reconstructed candidate.
Under this common setup, we use four primary metrics to measure complete and near-complete reconstruction and to quantify fine-grained behavioral correctness. \textbf{Solved Rate} reports the fraction of fully reconstructed websites, while \textbf{Almost-Solved Rate} reports the fraction reaching at least 95\% Test Pass Rate, including fully solved websites.
\textbf{Cross-Layer Test Pass Rate} measures the fraction of executable cross-layer tests passed under strict joint verification, while \textbf{Cross-Layer Reward} captures partial assertion-level correctness within each test. \textbf{Interface}, \textbf{Service}, and \textbf{Persistence Assertion Rewards} further attribute partial correctness to the corresponding verification layers.
Appendix~\ref{app:experimental-details} provides complete inference settings, Appendix~\ref{app:execution-environment} describes the isolated Task and evaluation environments, and Appendix~\ref{app:evaluation-metrics} formalizes the metric definitions and aggregation rules.

\subsection{Main Results}
\label{sec:main-results}

The main results \reportchange{in Tables~\ref{tab:main-results} and~\ref{tab:difficulty-results} reveal three} central findings. \textbf{1) Frontier LLMs remain far from complete real-world application reconstruction.} \reportchange{GPT-6.3 Astra} achieves the strongest overall performance, \reportchange{yet fails to fully reconstruct a single application.} \reportchange{Its Cross-Layer Test Pass Rate of 41.02 exceeds those of the other four models by 14.20 to 21.79 percentage points.} These results demonstrate that current LLMs remain far from achieving reliable end-to-end reconstruction of real-world applications. \textbf{2) Current LLMs reconstruct behavioral fragments, not coherent systems.} Cross-Layer Reward exceeds Cross-Layer Test Pass Rate for every model by \reportchange{24.75 to 35.92} percentage points. This gap shows that models frequently satisfy individual assertions but fail to preserve correctness jointly across the interface, service, and persistence layers within a complete test, revealing a severe limitation in their ability to integrate behavior vertically across system layers. This partial correctness deteriorates further at the application level. \reportchange{Although Cross-Layer Test Pass Rates range from 19.23 to 41.02, no model fully reconstructs a single application.} This disparity shows that models can reproduce individual behaviors but remain severely limited in their ability to coordinate those behaviors horizontally across state-dependent workflows. Current LLMs therefore lack the compositional capability to integrate application behavior both vertically across system layers and horizontally across state-dependent workflows.

\begin{table}[H]
  \centering
  \caption{\reportchange{Main results, with best and second-best values bolded and underlined.}}
  \label{tab:main-results}

  \fontsize{8}{9.5}\selectfont
  \setlength{\aboverulesep}{1pt}\setlength{\belowrulesep}{1pt}
  \setlength{\tabcolsep}{1pt}
  \renewcommand{\arraystretch}{1.30}
  \begin{tabular*}{\linewidth}{@{\extracolsep{\fill}}lccccccc@{}}
    \toprule
    \multirow{2}{*}{\textbf{Model}}
    & \multicolumn{2}{c}{\textbf{Application Level}}
    & \textbf{Test Level}
    & \multicolumn{4}{c}{\textbf{Assertion-Level Rewards}} \\
    \cmidrule(lr){2-3}\cmidrule(lr){4-4}\cmidrule(lr){5-8}
    & Solved
    & Almost
    & Pass Rate
    & Cross-Layer
    & Interface
    & Service
    & Persistence \\
    \midrule
    \reportchange{\modelicon{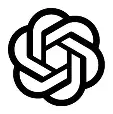} GPT-6.1 Sol\,\effortbadge{high}} & \reportchange{\normalsize 0/40} & \reportchange{\normalsize 0/40} & \reportchange{\normalsize 19.23\%} & \reportchange{\normalsize 55.14\%} & \reportchange{\normalsize \underline{64.76\%}} & \reportchange{\normalsize 47.56\%} & \reportchange{\normalsize 44.67\%} \\
    \reportchange{\modelicon{gpt-5.6-sol} GPT-6.3 Astra\,\effortbadge{high}} & \reportchange{\normalsize 0/40} & \reportchange{\normalsize 0/40} & \reportchange{\normalsize \textbf{41.02\%}} & \reportchange{\normalsize \textbf{71.62\%}} & \reportchange{\normalsize \textbf{77.45\%}} & \reportchange{\normalsize \textbf{67.40\%}} & \reportchange{\normalsize \textbf{64.51\%}} \\
    \reportchange{\modelicon{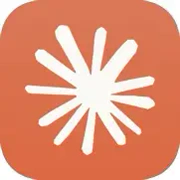} Claude Opus 5\,\effortbadge{high}} & \reportchange{\normalsize 0/40} & \reportchange{\normalsize 0/40} & \reportchange{\normalsize 23.08\%} & \reportchange{\normalsize 47.83\%} & \reportchange{\normalsize 52.07\%} & \reportchange{\normalsize 43.02\%} & \reportchange{\normalsize 39.08\%} \\
    \reportchange{\modelicon{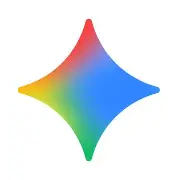} Gemini 4 Neon\,\effortbadge{high}} & \reportchange{\normalsize 0/40} & \reportchange{\normalsize 0/40} & \reportchange{\normalsize 25.16\%} & \reportchange{\normalsize \underline{58.83\%}} & \reportchange{\normalsize 62.33\%} & \reportchange{\normalsize 53.40\%} & \reportchange{\normalsize \underline{51.09\%}} \\
    \reportchange{\modelicon{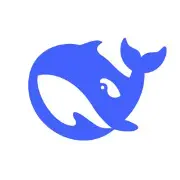} DeepSeek V4.1 Flash 1214\,\effortbadge{high}} & \reportchange{\normalsize 0/40} & \reportchange{\normalsize 0/40} & \reportchange{\normalsize \underline{26.82\%}} & \reportchange{\normalsize 57.71\%} & \reportchange{\normalsize 62.27\%} & \reportchange{\normalsize \underline{53.82\%}} & \reportchange{\normalsize 46.78\%} \\
    \bottomrule
  \end{tabular*}
\end{table}

\begin{figure}[H]
  \centering
  \includegraphics[width=\linewidth]{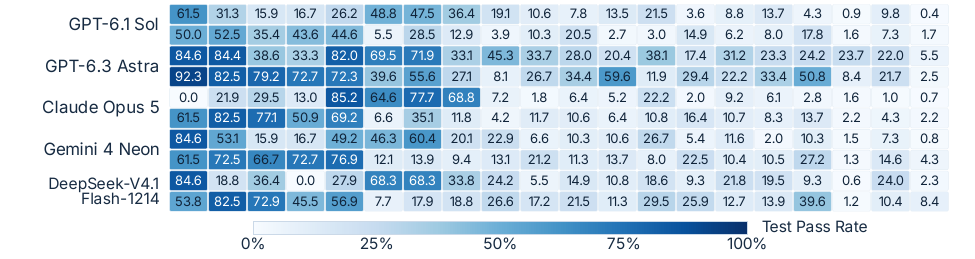}
  \caption{\reportchange{Website-level Test Pass Rates. Each model occupies two consecutive rows. Website order and scores correspond to Appendix~\ref{app:website-test-pass-rates}, filled down columns within each row pair.}}
  \label{fig:website-score-heatmap}
\end{figure}

\begingroup
\setlength{\intextsep}{4pt}
\vspace{-1.1\baselineskip}
\begin{wraptable}{r}{0.49\linewidth}
  \centering
  \newsavebox{\difficultybox}\sbox{\difficultybox}{%
  \scriptsize\color{reportblue}
  \setlength{\tabcolsep}{3pt}
  \setlength{\aboverulesep}{1pt}\setlength{\belowrulesep}{1pt}
  \begin{tabular}{@{}lccc@{}}
  \toprule
  Model & \difficultycountbadge{Easy}{10} & \difficultycountbadge{Medium}{20} & \difficultycountbadge{Hard}{10} \\
  \midrule
\modelicon{gpt-5.6-sol} GPT-6.1 Sol & 37.78 & 16.30 & 6.54 \\
\modelicon{gpt-5.6-sol} GPT-6.3 Astra & 72.19 & 35.17 & 21.54 \\
\modelicon{claude-opus-5} Claude Opus 5 & 49.09 & 19.47 & 4.30 \\
\modelicon{gemini-3.1-pro} Gemini 4 Neon & 56.99 & 17.82 & 7.99 \\
\modelicon{deepseek-v4.1-flash} DeepSeek V4.1 Flash 1214 & 47.92 & 23.23 & 12.92 \\
\midrule Mean & 52.79 & 22.40 & 10.66 \\
  \bottomrule
  \end{tabular}}
  \edef\difficultywidth{\the\wd\difficultybox}
  \captionsetup{skip=3pt,font=footnotesize,width=\linewidth,justification=centering,singlelinecheck=false}
  \caption{\reportchange{Mean Test Pass Rate by difficulty.}}
  \label{tab:difficulty-results}
  \noindent\resizebox{\linewidth}{!}{\usebox{\difficultybox}}
\end{wraptable}
\noindent\reportchange{\textbf{3) Test pass rates decline with website complexity.} We use the number of validated tests as a proxy for the functional complexity of a website. As shown in Figure~\ref{fig:website-score-heatmap}, all five models tend to achieve lower test pass rates on more complex websites. As shown in Table~\ref{tab:difficulty-results}, the mean Test Pass Rate across the five models falls from 52.79 on easy tasks to 22.40 on medium tasks and 10.66 on hard tasks. The mean pass rate on hard tasks is only one fifth of that on easy tasks. GPT-6.3 Astra achieves the highest mean pass rate in all three difficulty groups. Yet even within the medium group, it leads DeepSeek V4.1 Flash 1214 by 48.3 percentage points on Docspell but trails it by 17.6 percentage points on PinePods.}\par
\endgroup
\clearpage

\Needspace{0.34\textheight}
\subsection{Ablation Studies}
\label{sec:ablation-studies}

\label{sec:cross-layer-ablation}

\leavevmode\par
\vspace{-\baselineskip}
\begin{wrapfigure}{R}{0.60\linewidth}
\vspace{-0.7\baselineskip}
\centering
\includegraphics[width=0.98\linewidth]{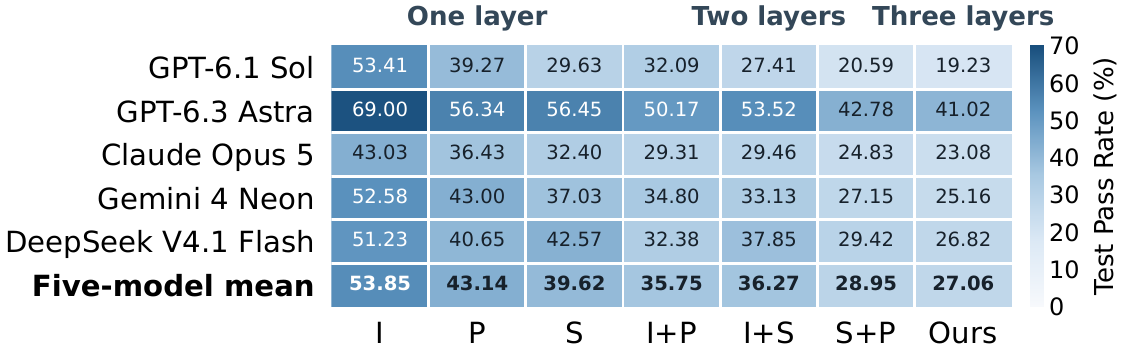}
\caption{Ablation of cross-layer verification. Each cell reports the Test Pass Rate under the indicated combination of interface (I), service (S), and persistence (P) assertions. Ours jointly verifies all three layers.}
\label{fig:cross-layer-ablation}
\vspace{-0.5\baselineskip}
\end{wrapfigure}

\noindent
\textbf{Partial-Layer Evaluation Overestimates Reconstruction Success.}
To quantify false acceptance under incomplete evaluation, we recompute the Test Pass Rate using all seven nonempty combinations of the interface, service, and persistence layers. For each combination, a test passes only if all assertions in the selected layers pass, while full three-layer verification serves as the reference for measuring false acceptance.
As shown in Figure~\ref{fig:cross-layer-ablation}, the mean Test Pass Rate is \reportchange{27.06} under full three-layer verification. Removing interface, persistence, or service verification increases it to \reportchange{28.95}, \reportchange{36.27}, and \reportchange{35.75}, respectively, while interface-only and persistence-only evaluation further increase it to \reportchange{53.85} and \reportchange{43.14}. Omitting any layer therefore allows behaviors that fail full verification to pass, showing that partial-layer evaluation overestimates reconstruction performance and that all three layers are necessary for strict evaluation.

\section{Analysis}
\label{sec:analysis}

\subsection{Automated Test Construction and Evaluator Reliability}
\label{sec:test-construction-reliability}

\label{sec:iterative-test-refinement}

\leavevmode\par
\vspace{-\baselineskip}
\begin{wrapfigure}{R}{0.50\linewidth}
\vspace{-0.7\baselineskip}
\centering
\includegraphics[width=\linewidth]{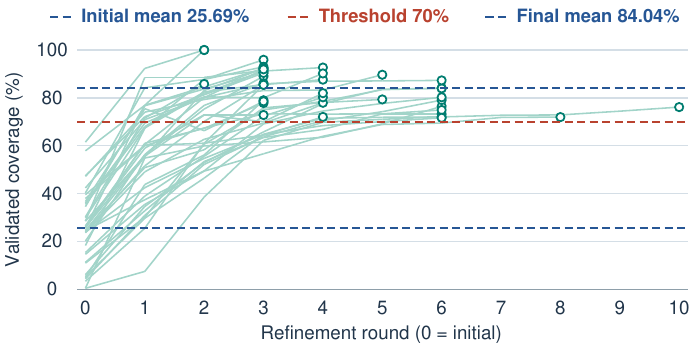}
\caption{Validated execution coverage over refinement rounds. Each curve represents one website and ends at its last executed round.}
\label{fig:refinement-coverage}
\vspace{-0.5\baselineskip}
\end{wrapfigure}

\noindent
\textbf{A Few Refinement Rounds Suffice to Produce High-Coverage Validated Tests.}
The evaluation harness executes each initial suite against its reference application in the planned order. A coding agent then diagnoses and repairs failures using the resulting assertion-level execution evidence, after which the harness resets the reference application and evaluates the refined suite again. We measure progress using validated execution coverage, the fraction of planned executions that pass reference validation. Its formal definition and the complete construction settings are provided in Appendix~\ref{app:test-suite-construction}. As shown in Figure~\ref{fig:refinement-coverage}, refinement increases the mean validated execution coverage across websites from \reportchange{25.69\%} for the initial suites to \reportchange{84.04\%} for the final suites. Curve termination indicates that no further refinement was executed rather than that coverage had converged. \reportchange{To assess further gains, we continued refinement on 18 websites that had met the minimum requirements. Coverage improved on 17 of them, rising from 70.06\% to 81.98\% on Crater.}

\par\WFclear\clearpage
\leavevmode\par
\vspace{-0.5\baselineskip}
\begin{wrapfigure}{R}{0.46\linewidth}
  \vspace{-0.8\baselineskip}
  \centering
  \includegraphics[width=\linewidth]{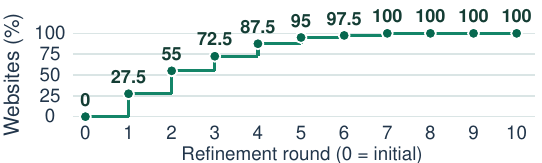}
  \captionsetup{skip=5pt}
  \caption{Cumulative percentage of websites reaching 70\% validated execution coverage by each refinement round.}
  \label{fig:refinement-threshold-attainment}
  \vspace{-0.5\baselineskip}
\end{wrapfigure}

\noindent\textbf{All Test Suites Reach the Threshold within a Few Rounds.}
As shown in Figure~\ref{fig:refinement-threshold-attainment}, none of the initial test suites reaches 70\% validated execution coverage, whereas all \reportchange{40} suites reach this acceptance threshold within seven refinement rounds. After one refinement round, \reportchange{11} suites reach the threshold, increasing to \reportchange{22} within two rounds and \reportchange{29} within three rounds. The cumulative threshold-attainment curve demonstrates that reference-grounded refinement efficiently converts imperfect initial suites into accepted evaluators within only a few rounds.

\par
\WFclear
\begin{wraptable}{R}{0.60\linewidth}
  \vspace{-0.8\baselineskip}
  \centering
  \caption{\reportchange{Fixed-candidate evaluation repeatability across five runs. Values are mean $\pm$ sample SD. Agreement is the mean pairwise node-level agreement over all 10 run pairs. The last row macro-averages the 12 pairs, and its $\pm$ value is the mean of the per-pair sample SDs.}}
  \label{tab:evaluator-repeatability}
  \scriptsize
  \renewcommand{\arraystretch}{1.08}
  \setlength{\tabcolsep}{2.0pt}
  \begin{tabular*}{\linewidth}{@{\extracolsep{\fill}}llccc@{}}
    \toprule
    \reportchange{Task} & \reportchange{Model} & Pass Rate & Cross-Layer Reward & Agreement \\
    \midrule
    \multirow{3}{*}{\reportchange{CKAN}} & \reportchange{GPT-6.3 Astra} & \reportchange{$50.83 \pm 0.19$} & \reportchange{$73.28 \pm 0.23$} & \reportchange{99.65} \\
     & \reportchange{Gemini 4 Neon} & \reportchange{$27.45 \pm 0.44$} & \reportchange{$64.85 \pm 0.28$} & \reportchange{98.54} \\
     & \reportchange{DeepSeek V4.1 Flash 1214} & \reportchange{$39.68 \pm 0.13$} & \reportchange{$70.00 \pm 0.19$} & \reportchange{99.56} \\
    \addlinespace[1.5pt]
    \multirow{3}{*}{\reportchange{ODD Platform}} & \reportchange{GPT-6.3 Astra} & \reportchange{$34.70 \pm 0.49$} & \reportchange{$84.47 \pm 0.38$} & \reportchange{99.21} \\
     & \reportchange{Gemini 4 Neon} & \reportchange{$11.06 \pm 0.65$} & \reportchange{$56.13 \pm 1.51$} & \reportchange{98.08} \\
     & \reportchange{DeepSeek V4.1 Flash 1214} & \reportchange{$22.25 \pm 0.72$} & \reportchange{$49.54 \pm 0.70$} & \reportchange{98.81} \\
    \addlinespace[1.5pt]
    \multirow{3}{*}{\reportchange{Redmine}} & \reportchange{GPT-6.3 Astra} & \reportchange{$22.11 \pm 0.28$} & \reportchange{$54.76 \pm 0.47$} & \reportchange{98.76} \\
     & \reportchange{Gemini 4 Neon} & \reportchange{$14.70 \pm 0.17$} & \reportchange{$42.13 \pm 0.12$} & \reportchange{99.30} \\
     & \reportchange{DeepSeek V4.1 Flash 1214} & \reportchange{$11.23 \pm 0.53$} & \reportchange{$35.86 \pm 0.92$} & \reportchange{98.13} \\
    \addlinespace[1.5pt]
    \multirow{3}{*}{\reportchange{Sylius}} & \reportchange{GPT-6.3 Astra} & \reportchange{$22.31 \pm 0.19$} & \reportchange{$75.97 \pm 0.31$} & \reportchange{99.79} \\
     & \reportchange{Gemini 4 Neon} & \reportchange{$7.33 \pm 0.00$} & \reportchange{$57.26 \pm 0.28$} & \reportchange{100.00} \\
     & \reportchange{DeepSeek V4.1 Flash 1214} & \reportchange{$24.16 \pm 0.09$} & \reportchange{$63.18 \pm 0.20$} & \reportchange{99.77} \\
    \midrule
    \multicolumn{2}{@{}l}{\reportchange{Macro average (12 pairs)}} & \reportchange{$23.99 \pm 0.32$} & \reportchange{$60.62 \pm 0.47$} & \reportchange{99.13} \\
    \bottomrule
  \end{tabular*}
  \vspace{-0.5\baselineskip}
\end{wraptable}

\noindent
\textbf{Fixed-Candidate Evaluation Is Highly Reproducible.}
\reportchange{We evaluate three fixed candidates on each of four websites under an unchanged Judge configuration, repeating each evaluation five times: one main run and four re-evaluations.} \reportchange{For each of the 12 task--model pairs,} Table~\ref{tab:evaluator-repeatability} reports \reportchange{the mean and sample standard deviation of Pass Rate and Cross-Layer Reward across five runs, together with mean pairwise node-level agreement.} Appendix Table~\ref{tab:evaluator-repeatability-runs} reports the complete run-level results. \reportchange{Across the 12 pairs, the mean standard deviation is 0.32 percentage points for Pass Rate and 0.47 percentage points for Cross-Layer Reward, with mean ranges of 0.81 and 1.11 percentage points; the maximum standard deviations are 0.72 and 1.51 percentage points.} \reportchange{Mean pairwise node agreement is 99.13\%.} \reportchange{This stability extends from the low-performing Sylius candidate to the strongest CKAN candidate.} The consistently low variation across applications with widely varying scores demonstrates strong evaluator reproducibility.

\subsection{Agent Trajectory Analysis}
\label{sec:trajectory-efficiency-analysis}

We analyze agent trajectories to characterize model-specific development strategies and closed-loop engineering capabilities. \reportchange{GPT-6.1 Sol averages the fewest turns per task at 61.0, while DeepSeek V4.1 Flash 1214 averages the most at 375.7.} In the following analysis, we normalize trajectory progress to compare strategy evolution independently of trajectory length. Complete trajectory statistics are provided in Appendix~\ref{app:trajectory-analysis}.

\begin{wrapfigure}[10]{r}{0.46\linewidth}
  \vspace{-0.7\baselineskip}
  \centering
  \includegraphics[width=\linewidth]{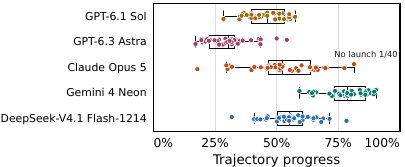}
  \captionsetup{font=footnotesize,skip=3pt}
  \caption{\reportchange{First launch attempt by trajectory progress.}}
  \label{fig:first-candidate-launch}
\end{wrapfigure}
\noindent\textbf{\reportchange{First Candidate Launch.}}
\reportchange{To compare how early models attempt to run their implementations, we divide the turn number of the first launch attempt by the total number of turns in each trajectory. We then average this fraction across websites with at least one launch attempt. As shown in Figure~\ref{fig:first-candidate-launch}, GPT-6.3 Astra makes its first launch attempt earliest, at 30.1\% of trajectory progress on average. Gemini 4 Neon makes its first attempt latest, at 78.5\%. The other three models first attempt to launch their applications near the trajectory midpoint, with averages ranging from 46.1\% to 55.1\%.}
\par\WFclear\enlargethispage{12pt}

\begin{wraptable}[7]{r}{0.286\linewidth}
  \vspace{-1.0\baselineskip}
  \centering\scriptsize
  \captionsetup{font=footnotesize,justification=centering,skip=3pt}
  \caption{\reportchange{Post-launch \actionlabel{Probe} share.}}
  \label{tab:post-launch-probe}
  \renewcommand{\arraystretch}{0.94}
  \begin{tabular}{@{}l@{\hspace{6pt}}c@{}}
    \toprule
    \reportchange{Model} & \reportchange{Share} \\
    \midrule
    \reportchange{GPT-6.1 Sol} & \reportchange{21.56\%} \\
    \reportchange{GPT-6.3 Astra} & \reportchange{17.75\%} \\
    \reportchange{Claude Opus 5} & \reportchange{4.04\%} \\
    \reportchange{Gemini 4 Neon} & \reportchange{0.20\%} \\
    \reportchange{DeepSeek-V4.1 Flash-1214} & \reportchange{3.25\%} \\
    \bottomrule
  \end{tabular}
\end{wraptable}
\noindent\textbf{Models Adopt Distinct Development Strategies.}
\reportchange{As shown in the top row of Figure~\ref{fig:model-development-dynamics}, Claude Opus 5, Gemini 4 Neon, and DeepSeek-V4.1 Flash-1214 exhibit the clearest staged strategies, with \actionlabel{Probe} dominating early, \actionlabel{Write} becoming more frequent toward the trajectory midpoint, and \actionlabel{Verify} overtaking \actionlabel{Probe} late in the trajectory. Gemini 4 Neon stands out for its pronounced peak in \actionlabel{Write} near the trajectory midpoint. None of the other models exhibits a comparable peak. In contrast to these three models, GPT-6.1 Sol and GPT-6.3 Astra continue to probe the reference application frequently after they begin verifying their implementations.}
\par\WFclear\newpage
\begingroup
\setlength{\intextsep}{2pt}
\begin{figure}[H]
  \centering
  \setlength{\abovecaptionskip}{4pt}
  \includegraphics[width=0.93\linewidth]{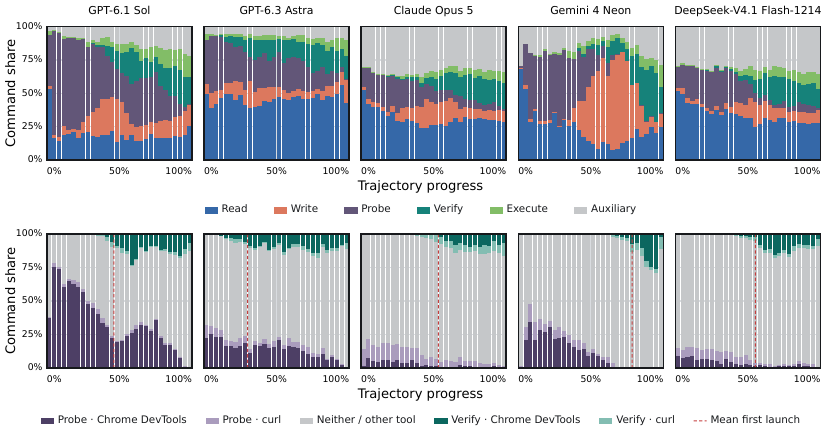}
  \caption{\reportchange{Model-specific development strategies over normalized trajectory progress. Both rows show atomic-command shares in 30 turn-progress bins, averaged across websites. Dashed lines mark mean first launch attempt. Auxiliary includes directory changes with \texttt{cd}, separators printed with \texttt{echo}, and commands with unclear intent.}}
  \label{fig:model-development-dynamics}
  \vspace{-0.6\baselineskip}
\end{figure}
\endgroup

\noindent\reportchange{As shown in Table~\ref{tab:post-launch-probe}, \actionlabel{Probe} accounts for 21.56\% of atomic commands after the first launch attempt for GPT-6.1 Sol and 17.75\% for GPT-6.3 Astra. This share is at most 4.04\% for the other three models.}

\reportchange{Despite these temporal differences, \actionlabel{Read} is the most frequent action on average across models, accounting for 30.86\% of atomic commands, as reported in Table~\ref{tab:action-composition-statistics}. \actionlabel{Probe} and \actionlabel{Verify} together account for 31.40\% of atomic commands. This substantial share demonstrates that webProgramBench is fundamentally more than a code-generation task, as nearly one third of atomic commands are devoted to behavioral exploration and verification.}

\reportchange{Models differ in how they divide their efforts between exploration and verification. The share of \actionlabel{Probe} commands is about twice that of \actionlabel{Verify} commands for GPT-6.3 Astra and Gemini 4 Neon and nearly three times as high for GPT-6.1 Sol. Claude Opus 5 and DeepSeek-V4.1 Flash-1214 allocate more similar shares to \actionlabel{Probe} and \actionlabel{Verify}. Both GPT models also devote a smaller share of their commands to auxiliary operations. \actionlabel{Auxiliary} commands account for 7.51\% of commands for GPT-6.3 Astra and 13.75\% for GPT-6.1 Sol, compared with 24.06\% to 33.38\% for the other three models.}

\begin{table}[H]
  \centering
  \caption{\reportchange{Overall atomic-command composition across 40 websites for each of the five models. Shares are computed per website and then averaged.}}
  \label{tab:action-composition-statistics}
  \small
  \setlength{\tabcolsep}{4.5pt}
  \renewcommand{\arraystretch}{1.12}
  \begin{tabular}{@{}lccccccc@{}}
    \toprule
    \multicolumn{1}{@{}c}{Model} & \reportchange{\actionlabel{Read}} & \reportchange{\actionlabel{Write}} & \reportchange{\actionlabel{Probe}} & \reportchange{\actionlabel{Verify}} & \reportchange{\actionlabel{Execute}} & \reportchange{\actionlabel{Auxiliary}} & \reportchange{\actionlabel{Probe}+\actionlabel{Verify}} \\
    \midrule
    \modelicon{gpt-5.6-sol} \reportchange{GPT-6.1 Sol} & \reportchange{18.92\%} & \reportchange{11.48\%} & \reportchange{35.54\%} & \reportchange{12.73\%} & \reportchange{7.59\%} & \reportchange{13.75\%} & \reportchange{48.26\%} \\
    \modelicon{gpt-5.6-sol} \reportchange{GPT-6.3 Astra} & \reportchange{46.81\%} & \reportchange{8.44\%} & \reportchange{21.59\%} & \reportchange{11.76\%} & \reportchange{3.90\%} & \reportchange{7.51\%} & \reportchange{33.34\%} \\
    \modelicon{claude-opus-5} \reportchange{Claude Opus 5} & \reportchange{32.01\%} & \reportchange{8.43\%} & \reportchange{12.66\%} & \reportchange{9.77\%} & \reportchange{3.76\%} & \reportchange{33.38\%} & \reportchange{22.43\%} \\
    \modelicon{gemini-3.1-pro} \reportchange{Gemini 4 Neon} & \reportchange{23.01\%} & \reportchange{16.82\%} & \reportchange{20.35\%} & \reportchange{10.60\%} & \reportchange{5.16\%} & \reportchange{24.06\%} & \reportchange{30.95\%} \\
    \modelicon{deepseek-v4.1-flash} \reportchange{DeepSeek-V4.1 Flash-1214} & \reportchange{33.53\%} & \reportchange{7.28\%} & \reportchange{12.02\%} & \reportchange{10.02\%} & \reportchange{4.68\%} & \reportchange{32.48\%} & \reportchange{22.04\%} \\
    \midrule
    Model mean & \reportchange{30.86\%} & \reportchange{10.49\%} & \reportchange{20.43\%} & \reportchange{10.97\%} & \reportchange{5.02\%} & \reportchange{22.23\%} & \reportchange{31.40\%} \\
    \bottomrule
  \end{tabular}
\end{table}

\noindent\textbf{\actionlabel{Probe} and \actionlabel{Verify} Interaction Channels.}
\reportchange{The bottom row of Figure~\ref{fig:model-development-dynamics} shows that \actionlabel{Probe} is concentrated early in development, whereas \actionlabel{Verify} becomes more prominent after the first launch attempt. Both GPT models continue to probe the reference application frequently as they verify their implementations. To examine how agents interact with each application during these activities, we further break down \actionlabel{Probe} and \actionlabel{Verify} commands by interaction channel in Table~\ref{tab:probe-verify-channel-statistics}. Both GPT models favor Chrome DevTools during \actionlabel{Probe} and \actionlabel{Verify}. For GPT-6.1 Sol, Chrome DevTools use falls from 88.1\% of \actionlabel{Probe} commands to 67.3\% of \actionlabel{Verify} commands. For GPT-6.3 Astra, it rises from 60.9\% to 65.9\%. Like both GPT models, Gemini 4 Neon uses Chrome DevTools for more than half of its commands in both activities, although the share falls slightly from 55.8\% during \actionlabel{Probe} to 50.9\% during \actionlabel{Verify}. By contrast, DeepSeek-V4.1 Flash-1214 favors curl during \actionlabel{Probe} but switches to Chrome DevTools during \actionlabel{Verify}. Its Chrome DevTools share nearly doubles from 27.7\% to 55.0\%. Claude Opus 5 relies most heavily on curl during \actionlabel{Probe}, using it for 62.0\% of \actionlabel{Probe} commands. During \actionlabel{Verify}, it uses curl and Chrome DevTools at similar rates of 37.3\% and 39.6\%, respectively. These patterns show that interaction-channel choice depends jointly on the model and the development activity.}

\begin{table}[H]
  \centering
  \caption{\reportchange{Interaction channels used by \actionlabel{Probe} and \actionlabel{Verify} commands. Shares are computed per website and then averaged. Websites without the corresponding action are excluded. Other channels account for the remainder.}}
  \label{tab:probe-verify-channel-statistics}
  \small
  \setlength{\tabcolsep}{6pt}
  \renewcommand{\arraystretch}{1.12}
  \begin{tabular}{@{}lcccc@{}}
    \toprule
    & \multicolumn{2}{c}{\actionlabel{Probe}} & \multicolumn{2}{c}{\actionlabel{Verify}} \\
    \cmidrule(lr){2-3}\cmidrule(lr){4-5}
    \multicolumn{1}{@{}c}{Model} & \reportchange{curl} & \reportchange{Chrome DevTools} & \reportchange{curl} & \reportchange{Chrome DevTools} \\
    \midrule
    \modelicon{gpt-5.6-sol} \reportchange{GPT-6.1 Sol} & \reportchange{6.29\%} & \reportchange{88.12\%} & \reportchange{11.33\%} & \reportchange{67.29\%} \\
    \modelicon{gpt-5.6-sol} \reportchange{GPT-6.3 Astra} & \reportchange{18.53\%} & \reportchange{60.88\%} & \reportchange{14.10\%} & \reportchange{65.92\%} \\
    \modelicon{claude-opus-5} \reportchange{Claude Opus 5} & \reportchange{62.02\%} & \reportchange{19.59\%} & \reportchange{37.30\%} & \reportchange{39.62\%} \\
    \modelicon{gemini-3.1-pro} \reportchange{Gemini 4 Neon} & \reportchange{30.30\%} & \reportchange{55.80\%} & \reportchange{22.02\%} & \reportchange{50.85\%} \\
    \modelicon{deepseek-v4.1-flash} \reportchange{DeepSeek-V4.1 Flash-1214} & \reportchange{38.33\%} & \reportchange{27.65\%} & \reportchange{19.66\%} & \reportchange{55.01\%} \\
    \bottomrule
  \end{tabular}
\end{table}

\noindent\textbf{Model Output Dynamics.}
\reportchange{As shown in the top row of Figure~\ref{fig:model-output-dynamics}, all five models generate more tokens per turn around the trajectory midpoint than at the beginning or end of development. The timing of these bursts varies across models.~The bottom row shows substantial differences in cumulative output across models. Claude Opus 5 generates the most completion tokens, averaging 514,365 per website, about 6.6 times as many as GPT-6.3 Astra. Yet its test pass rate is 23.08\%, compared with 41.02\% for GPT-6.3 Astra, as reported in Table~\ref{tab:main-results}. The two GPT models generate similar numbers of completion tokens per website, averaging 73,263 for GPT-6.1 Sol and 77,710 for GPT-6.3 Astra. Their test pass rates differ by 21.79 percentage points, the largest gap among the five models. These results suggest that output volume alone is a poor indicator of reconstruction performance. We interpret token counts descriptively because tokenization differs across model providers.}

\begingroup
\setlength{\intextsep}{6pt}
\begin{figure}[H]
  \centering
  \captionsetup{skip=4pt}
  \includegraphics[width=\linewidth]{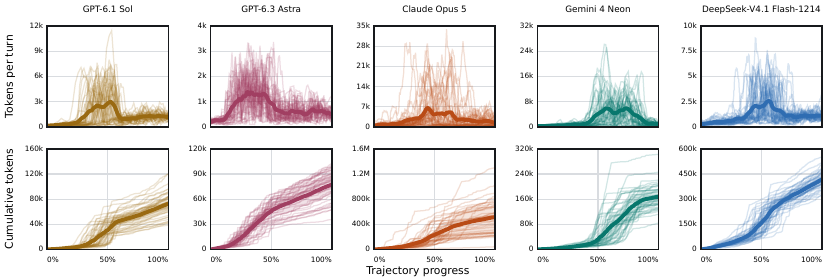}
  \caption{\reportchange{Model output dynamics over normalized trajectory progress. The top row shows completion tokens per turn smoothed with a centered moving average. The bottom row shows cumulative completion tokens. Thin curves represent individual websites, bold curves show pointwise means, and shading marks the interquartile range. Each panel uses its own linear scale.}}
  \label{fig:model-output-dynamics}
\end{figure}
\endgroup

\leavevmode\par
\vspace{-0.5\baselineskip}
\begin{wrapfigure}{R}{0.46\linewidth}
  \vspace{-0.7\baselineskip}
  \centering
  \captionsetup{font=footnotesize,skip=3pt}
  \includegraphics[width=\linewidth]{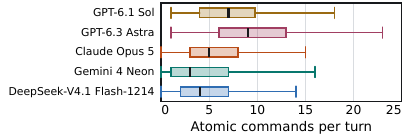}
  \caption{\reportchange{Atomic commands per turn.}}
  \label{fig:turn-comparability}
  \vspace{-0.8\baselineskip}
\end{wrapfigure}

\noindent\textbf{Atomic Commands Reveal What Turn Counts Hide.}
\reportchange{Conventional trajectory analyses count turns, implicitly treating each model response as a comparable unit of work. As shown in Figure~\ref{fig:turn-comparability}, the median number of atomic commands per turn ranges from 3 to 5 for Gemini 4 Neon, DeepSeek-V4.1 Flash-1214, and Claude Opus 5. Both GPT models pack more commands into each turn, with medians of 7 for GPT-6.1 Sol and 9 for GPT-6.3 Astra. As reported in Appendix Table~\ref{tab:main-trajectory-statistics}, GPT-6.3 Astra averages 1.44 times as many turns per task as Gemini 4 Neon but executes 2.83 times as many atomic commands per task. Counting turns alone thus understates the difference in command volume between the two models. We therefore propose extending turn-level trajectory analysis by decomposing each turn into atomic commands to examine how many commands agents execute per turn and which development activities they perform.}

\noindent\textbf{Pareto-Optimality Depends on How Agent Effort Is Measured.}
\reportchange{Figure~\ref{fig:pass-rate-efficiency} compares models by Cross-Layer Test Pass Rate under three measures of agent effort per task: output tokens, turns, and atomic commands. GPT-6.3 Astra achieves the highest test pass rate at 41.02\% and lies on all three Pareto frontiers. It also uses fewer output tokens, turns, and atomic commands than either Claude Opus 5 or DeepSeek-V4.1 Flash-1214. GPT-6.1 Sol joins GPT-6.3 Astra on the frontier for output tokens, and Gemini 4 Neon joins both models on the frontier for turns. When effort is measured by atomic commands, only Gemini 4 Neon and GPT-6.3 Astra remain on the frontier. GPT-6.1 Sol averages fewer turns per task than Gemini 4 Neon, 61.0 versus 73.9, yet executes more atomic commands, 444.1 versus 383.7, and achieves a lower test pass rate, 19.23\% versus 25.16\%. Thus, differences in how models group commands into turns can change which models appear Pareto-optimal.}

\begingroup
\setlength{\intextsep}{6pt}
\begin{figure}[H]
  \centering
  \captionsetup{skip=4pt}
  \includegraphics[width=\linewidth]{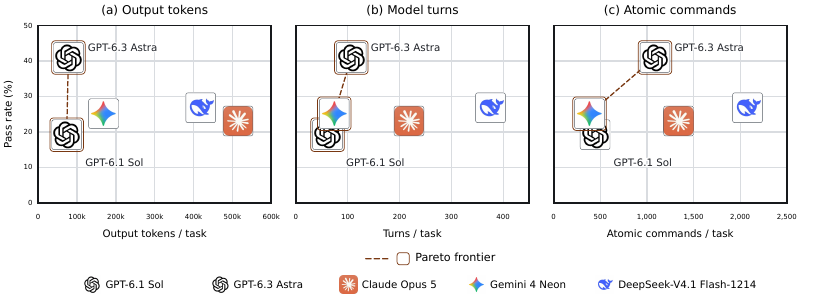}
  \caption{Pareto-optimal models under alternative measures of agent effort.}
  \label{fig:pass-rate-efficiency}
\end{figure}
\endgroup

\subsection{Analysis of Reconstructed Implementations}
\label{sec:implementation-analysis}

\phantomsection
\label{sec:language-preferences}
\noindent
\begin{minipage}[t]{0.41346\textwidth}
  \vspace{0pt}
  \centering
  \includegraphics[width=\linewidth]{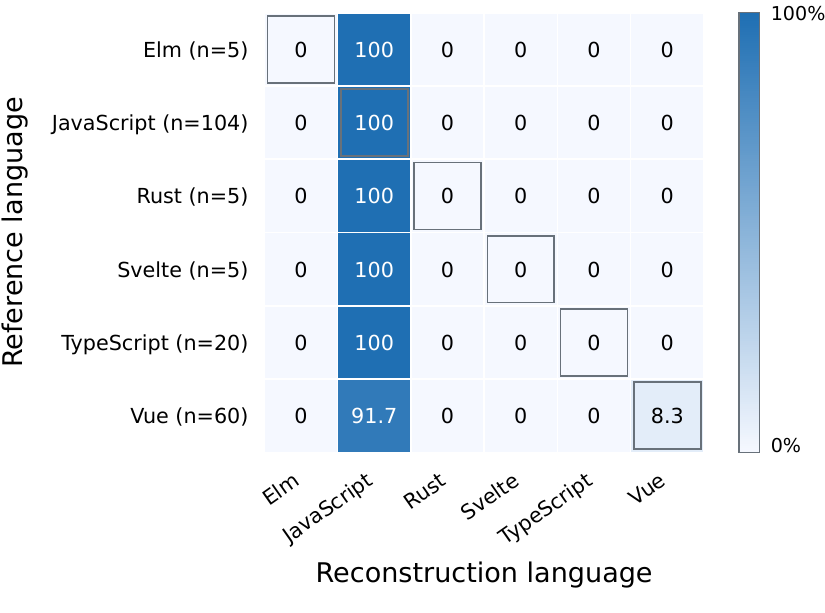}
  \captionof{figure}{\reportchange{Frontend language confusion matrix. Rows show reference languages; columns show reconstructed languages. Cell values and shading show row percentages; $n$ denotes attempts per reference language. Empty submissions are excluded.}}
  \label{fig:frontend-language-transitions}
\end{minipage}\hfill
\begin{minipage}[t]{0.55554\textwidth}
  \vspace{0pt}
  \centering
  \includegraphics[width=\linewidth]{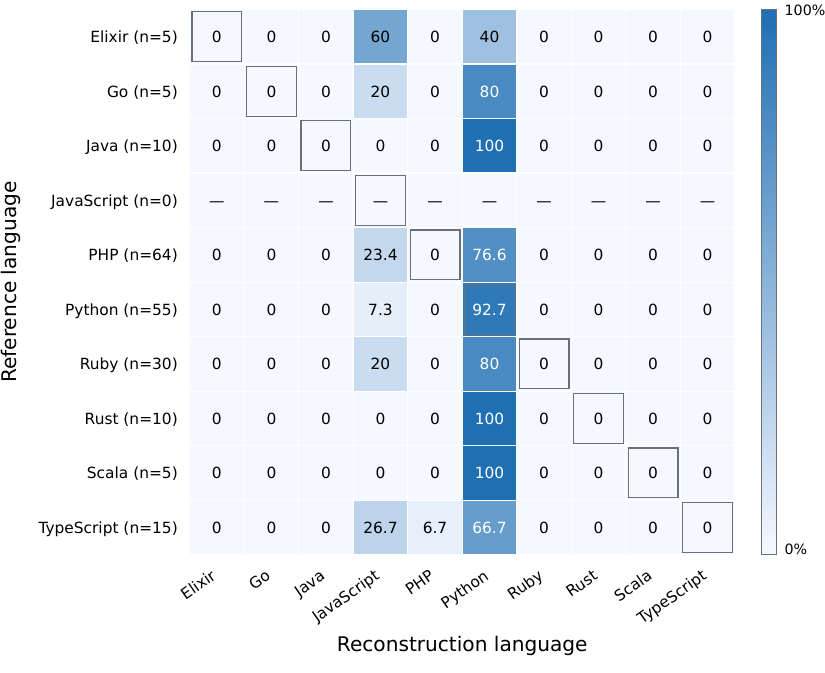}
  \captionof{figure}{Backend language \reportchange{confusion matrix. Rows show reference languages; columns show reconstructed languages.}}
  \label{fig:backend-language-transitions}
\end{minipage}\par
\noindent\textbf{LLMs Favor Python and JavaScript for Reconstruction.} We analyze client-side and server-side language choices separately. \reportchange{As shown in Figure~\ref{fig:frontend-language-transitions}, LLMs consistently choose JavaScript for client-side scripting, selecting it in 97.0\% of all reconstruction attempts and Vue in only 2.5\%, despite the diverse frontend languages of the reference applications. As shown in Figure~\ref{fig:backend-language-transitions}, Python and JavaScript account for 82.5\% and 16.5\% of all reconstruction attempts, respectively. PHP accounts for only 0.5\%, while none of the other backend languages used by the reference applications is selected. As shown in Table~\ref{tab:model-language-preferences}, all five models favor Python, but their language distributions differ. Gemini 4 Neon chooses JavaScript in 40.0\% of attempts, compared with 2.5\% to 20.0\% for the other four models.} We conjecture that the overall preference for Python and JavaScript may partly reflect their prevalence in code-training corpora, encouraging LLMs to favor these languages when selecting an implementation stack.

\begin{table}[H]
  \centering
  \caption{Backend language preferences by model. Each model row reports percentages over all \reportchange{40} reconstruction attempts, including empty implementations. Bold marks the most frequently chosen language within each model.}
  \label{tab:model-language-preferences}
  \small
  \setlength{\tabcolsep}{3pt}
  \renewcommand{\arraystretch}{1.12}
  \begin{tabular}{@{}lrrrrrrrrrrr@{}}
    \toprule
    Model & \rotatebox{55}{\languageicon{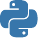}Python} & \rotatebox{55}{\reportchange{\languageicon{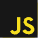}JS}} & \rotatebox{55}{\languageicon{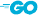}Go} & \rotatebox{55}{\languageicon{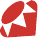}Ruby} & \rotatebox{55}{\reportchange{\languageicon{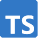}TS}} & \rotatebox{55}{\reportchange{\languageicon{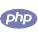}PHP}} & \rotatebox{55}{\reportchange{\languageicon{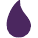}Elixir}} & \rotatebox{55}{\reportchange{\languageicon{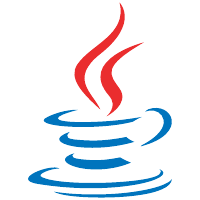}Java}} & \rotatebox{55}{\reportchange{\languageicon{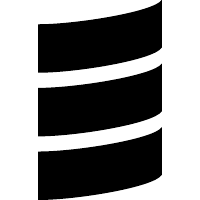}Scala}} & \rotatebox{55}{\reportchange{\languageicon{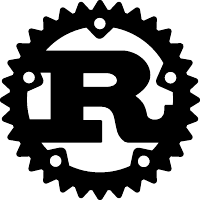}Rust}} & \rotatebox{55}{No impl.} \\
    \midrule
    \modelicon{gpt-5.6-sol} \reportchange{GPT-6.1 Sol} & \reportchange{\textbf{80.0\%}} & \reportchange{20.0\%} & \reportchange{0\%} & \reportchange{0\%} & \reportchange{0\%} & \reportchange{0\%} & \reportchange{0\%} & \reportchange{0\%} & \reportchange{0\%} & \reportchange{0\%} & \reportchange{0\%} \\
    \modelicon{gpt-5.6-sol} \reportchange{GPT-6.3 Astra} & \reportchange{\textbf{85.0\%}} & \reportchange{15.0\%} & \reportchange{0\%} & \reportchange{0\%} & \reportchange{0\%} & \reportchange{0\%} & \reportchange{0\%} & \reportchange{0\%} & \reportchange{0\%} & \reportchange{0\%} & \reportchange{0\%} \\
    \modelicon{claude-opus-5} Claude Opus 5 & \reportchange{\textbf{92.5\%}} & \reportchange{5.0\%} & \reportchange{0\%} & \reportchange{0\%} & \reportchange{0\%} & \reportchange{0\%} & \reportchange{0\%} & \reportchange{0\%} & \reportchange{0\%} & \reportchange{0\%} & \reportchange{2.5\%} \\
    \modelicon{gemini-3.1-pro} \reportchange{Gemini 4 Neon} & \reportchange{\textbf{60.0\%}} & \reportchange{40.0\%} & \reportchange{0\%} & \reportchange{0\%} & \reportchange{0\%} & \reportchange{0\%} & \reportchange{0\%} & \reportchange{0\%} & \reportchange{0\%} & \reportchange{0\%} & \reportchange{0\%} \\
    \modelicon{deepseek-v4.1-flash} DeepSeek-V4.1 Flash\reportchange{-1214} & \reportchange{\textbf{95.0\%}} & \reportchange{2.5\%} & \reportchange{0\%} & \reportchange{0\%} & \reportchange{0\%} & \reportchange{2.5\%} & \reportchange{0\%} & \reportchange{0\%} & \reportchange{0\%} & \reportchange{0\%} & \reportchange{0\%} \\
    \midrule
    Overall & \reportchange{82.5\%} & \reportchange{16.5\%} & \reportchange{0\%} & \reportchange{0\%} & \reportchange{0\%} & \reportchange{0.5\%} & \reportchange{0\%} & \reportchange{0\%} & \reportchange{0\%} & \reportchange{0\%} & \reportchange{0.5\%} \\
    \bottomrule
  \end{tabular}
\end{table}

\begin{figure}[H]
  \centering
  \includegraphics[width=\linewidth]{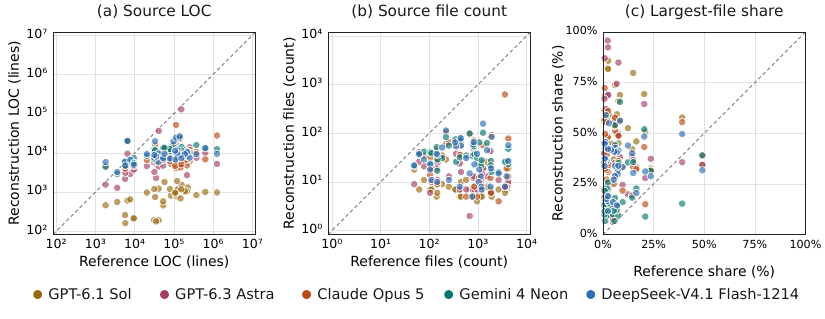}
  \caption{Source code organization of reference applications and their reconstructions. Panels compare (a) source lines of code, (b) source file counts, and (c) the largest file's share of total source bytes, combining client and server source code. \reportchange{Unlike the repository totals in Appendix~\ref{app:selected-websites}, these counts exclude dependencies, build artifacts, and tests.} Dashed lines indicate parity.}
  \label{fig:source-code-organization}
\end{figure}

\noindent\textbf{\reportchange{LLMs Produce Smaller and More Concentrated Codebases.}} As shown in Figure~\ref{fig:source-code-organization}(a), \reportchange{the median reconstruction-to-reference LOC ratio ranges from 10.6\% to 15.9\% for GPT-6.3 Astra, Claude Opus 5, Gemini 4 Neon, and DeepSeek-V4.1 Flash-1214. GPT-6.1 Sol reaches only 1.0\%, representing a reduction of roughly two orders of magnitude.} As shown in Figure~\ref{fig:source-code-organization}(b), \reportchange{GPT-6.1 Sol produces a median of only seven source files per application, compared with 13--34.5 for the other four models and 724 for the reference applications.} As shown in Figure~\ref{fig:source-code-organization}(c), \reportchange{the median largest-file share reaches 55.3\% for GPT-6.1 Sol. Gemini 4 Neon has the lowest share among the five models at 16.1\%, yet this remains substantially above the reference median of 5.5\%.}

\subsection{Ordered Stateful Evaluation for Application Reconstruction}
\label{app:stateful-evaluation}

\begin{figure}[H]
  \centering
  \includegraphics[width=\linewidth]{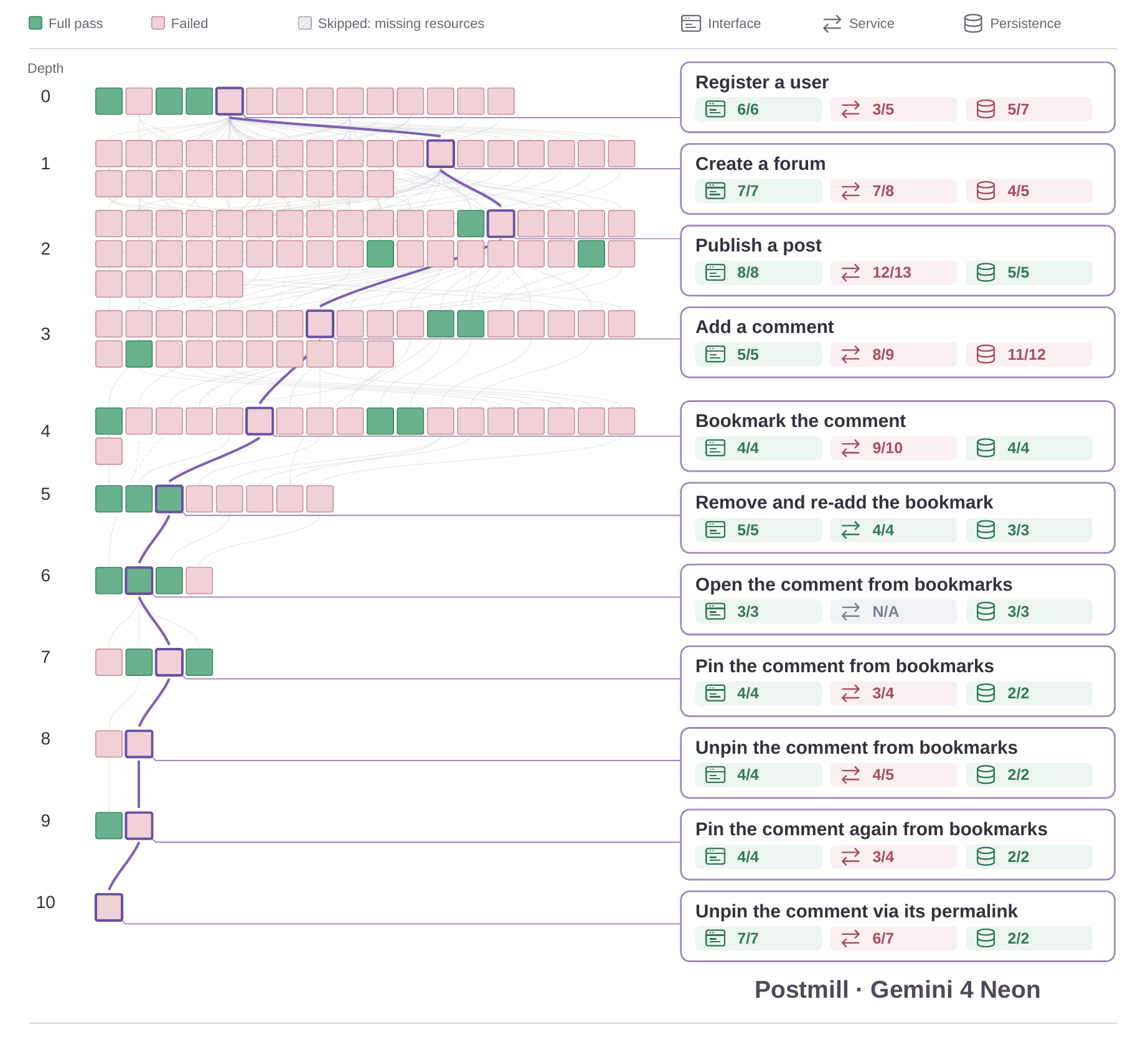}
  \caption{State-dependent evaluation of Postmill reconstructed by \reportchange{Gemini 4 Neon. Each card reports the assertion counts for one execution along the highlighted path.}}
  \label{fig:state-dependent-evaluation}
\end{figure}

Unlike function-level benchmarks, whose test cases can be executed independently, interactive applications expose behavior through workflows coupled by persistent state, identities, and sessions. webProgramBench resolves this ordering problem by compiling behavioral dependencies into an execution graph and carrying observed resources through a shared runtime variable pool. A failed execution does not prevent downstream tests from running when their required resources remain available\reportchange{. The evaluator skips a test only when it cannot resolve one or more required variables.} As shown in Figure~\ref{fig:state-dependent-evaluation}, \reportchange{the test for adding a comment in the Postmill application reconstructed by Gemini 4 Neon passes all five interface assertions but fails one of nine service assertions and one of twelve persistence assertions. The evaluator can still resolve the comment identifier and proceed to bookmark the comment. The bookmark test also fails one service assertion. The next test successfully removes and re-adds the bookmark. The test for opening the comment from bookmarks passes all applicable assertions. The evaluator then runs all four pin and unpin tests. Across the 151 nodes shown in the graph, the evaluator skips no tests due to missing variables.}

\section{Conclusion}
\label{sec:conclusion}

In this paper, we introduce webProgramBench, the first benchmark to rigorously evaluate whether coding agents can reconstruct production-scale stateful web applications from scratch through black-box interaction with live reference applications. Our novel executable cross-layer evaluation protocol jointly verifies behavior across the interface, service, and persistence layers, preventing shortcut solutions that merely mock the frontend from passing. Moreover, our fully automated test construction pipeline generates reference-validated, high-coverage executable tests without expert annotation and makes strict evaluation readily scalable to new websites. 
Our experiments show that frontier LLMs remain far from complete behavioral reconstruction\reportchange{. No model fully reconstructs a single website.}

\bibliography{iclr2027_conference}
\bibliographystyle{iclr2027_conference}

\clearpage
\appendix
\section{Automated Test-Suite Construction}
\label{app:test-suite-construction}

\begin{figure}[t!]
  \centering
  \includegraphics[width=\linewidth]{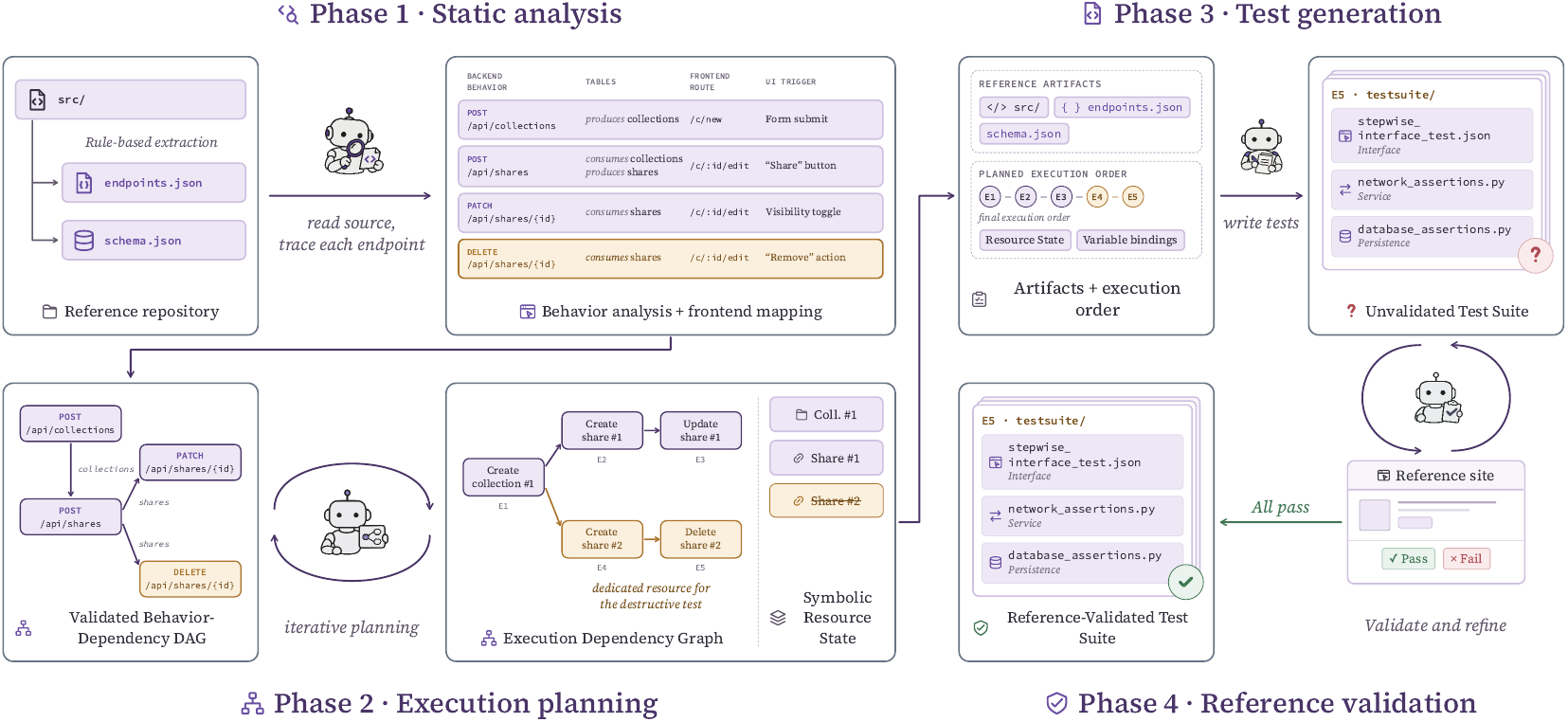}
  \caption{Overview of the automated test-suite construction pipeline. The pipeline comprises four phases, including static analysis, stateful execution planning, cross-layer test synthesis, and reference-grounded iterative refinement. Together, these phases produce an executable cross-layer test suite backed by strict reference validation.}
  \label{fig:test-suite-construction-pipeline}
\end{figure}

As shown in Figure~\ref{fig:test-suite-construction-pipeline}, our automated test-suite construction pipeline comprises four phases.

\noindent\textbf{Phase 1: Static analysis.}
The goal of static analysis is to construct a validated behavior-dependency DAG that provides the prerequisite structure for subsequent dynamic grounding and test ordering. In this graph, each node represents an endpoint behavior, and each directed edge points from a behavior that provides a persistent resource to one that requires it. The test-suite construction pipeline reuses the full endpoint metadata and database schema extracted during automated task construction. Guided by these structural inputs, a coding agent with specialized skills analyzes the reference implementation of each endpoint and produces a structured specification for each behavior.
Each behavior specification records its triggering conditions, request semantics, expected response, and required authentication context. The coding agent also identifies the database tables and columns that the behavior reads or writes. Each behavior specification also records the persistent resources it provides for subsequent behaviors and requires from prior behaviors.

We represent dependencies among endpoint behaviors through persistent resources, which capture the application state established by one behavior and required by another. Let $\mathcal{N}$ denote the set of identified endpoint-behavior nodes. For each node $n \in \mathcal{N}$, $\operatorname{Prov}(n)$ and $\operatorname{Req}(n)$ denote the persistent resources it provides and requires. We construct an initial candidate behavior-dependency graph $G_B^{(0)}=(\mathcal{N},\mathcal{E}_B^{(0)})$, where
\begin{equation}
n_i \rightarrow n_j
\quad \text{if} \quad
\operatorname{Prov}(n_i) \cap \operatorname{Req}(n_j) \neq \varnothing.
\label{eq:behavior-dependency-graph}
\end{equation}
Dedicated authentication endpoint behaviors are excluded during graph construction because the evaluation harness provisions identities and sessions separately. Endpoint behaviors that require authentication remain in the graph.

The initial graph may contain missing providers or cycles because resource annotations can be incomplete or inconsistent.
We flag a missing provider whenever no behavior is annotated as providing a required resource, and detect cycles by identifying nontrivial strongly connected components and self-loops.
A coding agent then selectively revises the specifications of the affected endpoint behaviors. For each missing provider, the agent either identifies an omitted provider behavior, removes an incorrect dependency, or confirms that the required resource is created during application initialization. Cycles are resolved by revisiting whether their edges represent genuine prerequisites.
Together, these revisions produce the validated behavior-dependency DAG, denoted by $G_B=(\mathcal{N},\mathcal{E}_B)$.

\noindent\textbf{Phase 2: Stateful execution planning.}
The static behavior-dependency DAG provides an initial traversal order for dynamic planning, allowing the coding agent to dynamically refine the initial order into a concrete execution plan without searching from scratch.
We denote the evolving Execution Dependency Graph by \(G_E=(\mathcal{T},\mathcal{D})\). Each node in \(\mathcal{T}\) represents a concrete execution instantiated from an endpoint behavior.
Each edge in \(\mathcal{D}\) represents a direct prerequisite between two executions. The same endpoint behavior may produce multiple execution nodes as it is instantiated under different application states. A topological ordering of \(G_E\) therefore defines a feasible test execution order.
Constructing each execution requires determining whether the application state established by preceding executions satisfies the behavior’s preconditions. We represent the latent application state relevant to test execution as a Symbolic Resource State $S=\{s_1,\ldots,s_M\}$. Each $s_j$ represents the symbolic state of an application resource that affects whether or how an endpoint behavior can be executed.

Following a topological ordering of the static DAG, the coding agent attempts to instantiate each endpoint behavior $n_i$ given the current Symbolic Resource State $S$ and Execution Dependency Graph $G_E$. We represent the result as an ordered sequence of concrete executions:
\begin{equation}
\mathbf{t}_i
=
\operatorname{Instantiate}(n_i,S,G_E).
\label{eq:execution-instantiation}
\end{equation}
If the current state already satisfies the behavior’s preconditions, $\mathbf{t}_i$ consists only of the target execution, $\mathbf{t}_i=\langle t_i^*\rangle$. If additional executions can establish the required preconditions, $\mathbf{t}_i$ consists of the necessary provider executions followed by the target execution, $\mathbf{t}_i=\langle t_i^{(1)},\ldots,t_i^{(\ell)},t_i^*\rangle$. If the required preconditions cannot be established, $\mathbf{t}_i$ is empty, $\mathbf{t}_i=\langle\rangle$, and the behavior remains pending.
The execution sequence is constructed incrementally. The effects of each newly instantiated execution $t\in\mathbf{t}_i$ are immediately applied to the Symbolic Resource State.
\begin{equation}
S
\leftarrow
\operatorname{Apply}\left(S,\operatorname{Eff}(t)\right).
\label{eq:symbolic-state-update}
\end{equation}
Here, $\operatorname{Eff}(t)$ denotes the resources created, modified, or deleted by $t$. Creation adds a new resource to $S$, modification updates the state of an existing resource, and deletion marks a resource as deleted without removing it from $S$.
The execution and its direct prerequisites are then added to the Execution Dependency Graph:
\begin{equation}
G_E
\leftarrow
\operatorname{Extend}\left(G_E,t\right).
\label{eq:execution-graph-update}
\end{equation}
As planning proceeds, the Symbolic Resource State and Execution Dependency Graph evolve jointly. Their updates are interdependent because each new execution changes the current state, while the updated state determines which executions can be added next.
Behaviors that remain pending after a complete traversal are retried in the next planning round under the same static order. Finally, topologically sorting the completed Execution Dependency Graph produces the final execution order $\Pi=\operatorname{TopologicalSort}(G_E)$ for the entire test suite.

\noindent\textbf{Phase 3: Cross-layer test synthesis.}
Given the planned execution order, the coding agent generates an executable cross-layer test for each concrete execution. Test construction begins by defining the required runtime variables from the execution's associated resources and the reference source code.
To maintain value consistency, the coding agent then synthesizes the three layers around the same runtime variables: a step-wise interaction procedure with functional checks for the interface layer, request and response assertions for the service layer, and database-state assertions for the persistence layer.
After generating the three-layer test logic, the coding agent instantiates the shared runtime variables with concrete test data. It produces string values that satisfy the inferred constraints and retrieves suitable public binary artifacts from the Internet, removing the need for manual data curation.
To reduce generation complexity, the coding agent synthesizes only behavior-specific browser steps and assertions, while a shared evaluation harness provides reusable infrastructure for GUI-agent orchestration, network capture, runtime-variable propagation, and database access.

Appendix~\ref{app:cross-layer-test-example} illustrates this design using a generated cross-layer test for the authenticated profile-update behavior in Online Judge. Together, the generated tests and instantiated data form an initial executable cross-layer test suite $\widehat{\mathcal{T}}^{(0)}$, which is subsequently validated and repaired on the reference application.

\noindent\textbf{Phase 4: Reference-grounded iterative refinement.}
The initial executable cross-layer test suite is generated by coding agents and may not faithfully capture the behavior of the reference application. Our pipeline uses an iterative loop to validate and refine it on the reference application. In each round, the evaluation harness executes every concrete test and records fine-grained evidence for every required assertion. For each test, the execution record contains the outcome of every interface action, the captured HTTP exchanges, the database checks, the authentication result, and the complete execution log.
Using the recorded evidence and relevant reference source code, a coding agent diagnoses each failing test and revises the corresponding behavior specification, runtime variables, test data, or cross-layer test logic. The refinement process preserves the planned execution order. An artifact allowlist confines every edit to the generated test suite. Integrity checks reject any out-of-scope change and restore the previous version.
After each round, the evaluation harness resets the reference application and executes the refined tests again. Let $\mathcal{T}_{\mathrm{valid}}^{(k)} \subseteq \mathcal{T}$ denote the concrete executions that pass reference validation after round $k$. We define the validated execution coverage as
\begin{equation}
C^{(k)}
=
\frac{
\left|\mathcal{T}_{\mathrm{valid}}^{(k)}\right|
}{
\left|\mathcal{T}\right|
}.
\label{eq:validated-execution-coverage}
\end{equation}
\reportchange{The standard protocol requires at least three refinement rounds after initial validation and coverage of at least 70\%.}\footnote{\reportchange{We generated the test suites for some websites using an earlier version of the pipeline. We plan to regenerate these suites with the current pipeline in a future release.}} \reportchange{We run additional rounds on selected websites to assess further gains.} Only reference-validated executions are retained in their planned order for the final test suite and benchmark score. The resulting suite provides an executable cross-layer evaluation backed by strict reference validation.

\clearpage
\begingroup
\raggedbottom
\section{End-to-End Benchmark Construction}
\label{app:end-to-end-construction}

Algorithm~\ref{alg:webprogrambench-construction} formalizes the construction of a webProgramBench instance. For a role $\rho$, $\operatorname{Agent}_{\rho}(X)$ denotes a coding-agent session initialized with role-specific instructions $\rho$ and context $X$. Operations nested within the session are executed by that agent using its available tools.

\begin{algorithm}[H]
\caption{End-to-End Construction of a webProgramBench Instance}
\label{alg:webprogrambench-construction}
{\scriptsize
\renewcommand{\algorithmiccomment}[1]{\hfill\textit{// #1}}
\begin{algorithmic}[1]
\REQUIRE $R$ denotes a pinned, deployable reference implementation; $\tau$ denotes a validated-execution acceptance threshold
\ENSURE $Q$ denotes an agent-facing reconstruction task; $L$ denotes a source blocklist; $\mathcal{T}^{*}$ denotes an ordered reference-validated executable test suite
\STATE \textit{--- Part I: Automated Task Construction ---}
\STATE \textbf{with} $\operatorname{Agent}_{\mathrm{task}}(R)$ \textbf{do}
\STATE \hspace{\algorithmicindent}$W \gets \texttt{DeployReference}(R)$ \COMMENT{$W$ denotes the live reference website}
\STATE \hspace{\algorithmicindent}$M \gets \texttt{ExtractMetadata}(R,W)$ \COMMENT{$M$ denotes endpoint and database metadata}
\STATE \hspace{\algorithmicindent}$C \gets \texttt{Sanitize}(M)$ \COMMENT{$C$ denotes sanitized contracts}
\STATE \hspace{\algorithmicindent}$Q \gets \texttt{PackageTask}(W,C)$ \COMMENT{$Q$ denotes the reconstruction task}
\STATE \textbf{end with}
\STATE $L \gets \operatorname{Agent}_{\mathrm{blocklist}}(R)$ \COMMENT{$L$ denotes the verified source blocklist}
\STATE \textit{--- Part II: Automated Test-Suite Construction ---}
\STATE \textit{--- Phase 1: Static Analysis ---}
\STATE \textbf{with} $\operatorname{Agent}_{\mathrm{static}}(R,M)$ \textbf{do}
\STATE \hspace{\algorithmicindent}$\mathcal{N} \gets \texttt{AnalyzeBehaviors}(R,M)$ \COMMENT{$\mathcal{N}$ denotes annotated endpoint behaviors}
\STATE \hspace{\algorithmicindent}$G_B^{(0)} \gets \texttt{BuildDependencyGraph}(\mathcal{N})$ \COMMENT{$G_B^{(0)}$ denotes the initial behavior-dependency graph}
\STATE \hspace{\algorithmicindent}$G_B \gets \texttt{ResolveCycles}\bigl(\texttt{ResolveMissingProviders}(G_B^{(0)})\bigr)$ \COMMENT{$G_B$ denotes the validated behavior-dependency DAG}
\STATE \textbf{end with}
\STATE \textit{--- Phase 2: Stateful Execution Planning ---}
\STATE \textbf{with} $\operatorname{Agent}_{\mathrm{planning}}(R,G_B)$ \textbf{do}
\STATE \hspace{\algorithmicindent}$S \gets \{s_1,\ldots,s_M\}$ \COMMENT{$S$ denotes the symbolic resource state}
\STATE \hspace{\algorithmicindent}$G_E=(\mathcal{T},\mathcal{D}) \gets (\emptyset,\emptyset)$ \COMMENT{$G_E$ denotes the execution-dependency graph}
\STATE \hspace{\algorithmicindent}$\mathcal{U} \gets \operatorname{TopologicalSort}(G_B)$ \COMMENT{$\mathcal{U}$ denotes unresolved behaviors in static order}
\STATE \hspace{\algorithmicindent}\textbf{repeat}
\STATE \hspace{2\algorithmicindent}$\mathcal{U}_{\mathrm{prev}} \gets \mathcal{U}$; $\mathcal{U} \gets \langle\rangle$
\STATE \hspace{2\algorithmicindent}\textbf{for each} $n_i \in \mathcal{U}_{\mathrm{prev}}$ \textbf{do}
\STATE \hspace{3\algorithmicindent}$\mathbf{t}_i \gets \operatorname{Instantiate}(n_i,S,G_E)$
\STATE \hspace{3\algorithmicindent}\textbf{if} $\mathbf{t}_i=\langle\rangle$ \textbf{then}
\STATE \hspace{4\algorithmicindent}$\mathcal{U} \gets \mathcal{U} \mathbin{\|} \langle n_i\rangle$
\STATE \hspace{3\algorithmicindent}\textbf{else}
\STATE \hspace{4\algorithmicindent}\textbf{for each} $t \in \mathbf{t}_i$ \textbf{do}
\STATE \hspace{5\algorithmicindent}$S \gets \operatorname{Apply}\left(S,\operatorname{Eff}(t)\right)$
\STATE \hspace{5\algorithmicindent}$G_E \gets \operatorname{Extend}\left(G_E,t\right)$
\STATE \hspace{4\algorithmicindent}\textbf{end for}
\STATE \hspace{3\algorithmicindent}\textbf{end if}
\STATE \hspace{2\algorithmicindent}\textbf{end for}
\STATE \hspace{\algorithmicindent}\textbf{until} $\mathcal{U}=\langle\rangle$ \textbf{or} $\mathcal{U}=\mathcal{U}_{\mathrm{prev}}$
\STATE \hspace{\algorithmicindent}$\Pi \gets \operatorname{TopologicalSort}(G_E)$ \COMMENT{$\Pi$ denotes the final execution order}
\STATE \textbf{end with}
\STATE \textit{--- Phase 3: Cross-Layer Test Synthesis ---}
\STATE \textbf{with} $\operatorname{Agent}_{\mathrm{synthesis}}(R,\Pi)$ \textbf{do}
\STATE \hspace{\algorithmicindent}$\widehat{\mathcal{T}}^{(0)} \gets \langle\rangle$ \COMMENT{$\widehat{\mathcal{T}}^{(0)}$ denotes the initial executable test suite}
\STATE \hspace{\algorithmicindent}\textbf{for each} $t \in \Pi$ \textbf{do}
\STATE \hspace{2\algorithmicindent}$V_t \gets \texttt{DefineRuntimeVariables}(t,R)$ \COMMENT{$V_t$ denotes shared runtime variables}
\STATE \hspace{2\algorithmicindent}$A_t \gets \texttt{SynthesizeCrossLayerLogic}(t,V_t,R)$ \COMMENT{$A_t$ denotes joint interface, service, and persistence logic}
\STATE \hspace{2\algorithmicindent}$X_t \gets \texttt{InstantiateTestData}(V_t,A_t)$ \COMMENT{$X_t$ denotes concrete test data}
\STATE \hspace{2\algorithmicindent}$\widehat{t} \gets \texttt{AssembleExecutableTest}(t,V_t,A_t,X_t)$
\STATE \hspace{2\algorithmicindent}$\widehat{\mathcal{T}}^{(0)} \gets \widehat{\mathcal{T}}^{(0)} \mathbin{\|} \langle\widehat{t}\rangle$
\STATE \hspace{\algorithmicindent}\textbf{end for}
\STATE \textbf{end with}
\end{algorithmic}}
\end{algorithm}
\newpage
\endgroup

\begin{algorithm}[H]
\ContinuedFloat
\def\theHalgorithm{continued.\arabic{algorithm}}
\caption{End-to-End Construction of a webProgramBench Instance (continued)}
{\small
\renewcommand{\algorithmiccomment}[1]{\hfill\textit{// #1}}
\begin{algorithmic}[1]
\setcounter{ALC@line}{47}
\STATE \textit{--- Phase 4: Reference-Grounded Iterative Refinement ---}
\STATE \reportchange{$k_{\min} \gets 3$ \algorithmiccomment{$\tau=0.70$. ContinueTrial requests an extra round for analysis}}
\STATE $k \gets 0$
\STATE \textbf{repeat}
\STATE \hspace{\algorithmicindent}$\texttt{ResetReference}(W)$
\STATE \hspace{\algorithmicindent}$Y^{(k)} \gets \texttt{ExecuteSuite}(W,\widehat{\mathcal{T}}^{(k)},\Pi)$ \COMMENT{$Y^{(k)}$ denotes fine-grained execution evidence}
\STATE \hspace{\algorithmicindent}$\mathcal{T}_{\mathrm{valid}}^{(k)} \gets \{t\in\mathcal{T}:\texttt{Pass}(\reportchange{\widehat{t}^{(k)}},Y^{(k)})\}$
\STATE \hspace{\algorithmicindent}\reportchange{$\widehat{\mathcal{T}}_{\mathrm{invalid}}^{(k)} \gets \{\widehat{t}^{(k)} : t \in \mathcal{T} \setminus \mathcal{T}_{\mathrm{valid}}^{(k)}\}$}
\STATE \hspace{\algorithmicindent}$C^{(k)} \gets \dfrac{|\mathcal{T}_{\mathrm{valid}}^{(k)}|}{|\mathcal{T}|}$
\STATE \hspace{\algorithmicindent}\reportchange{$\mathrm{stop} \gets (k \geq k_{\min}) \land (C^{(k)} \geq \tau) \land \neg\mathrm{ContinueTrial}(R,k)$}
\STATE \hspace{\algorithmicindent}\textbf{if} \reportchange{$\neg\mathrm{stop}$} \textbf{then}
\STATE \hspace{2\algorithmicindent}$\widetilde{\mathcal{T}}_{\mathrm{invalid}}^{(k+1)} \gets \operatorname{Agent}_{\mathrm{refinement}}(R,\widehat{\mathcal{T}}_{\mathrm{invalid}}^{(k)},Y^{(k)})$ \COMMENT{refine invalid tests only}
\STATE \hspace{2\algorithmicindent}$\widehat{\mathcal{T}}^{(k+1)} \gets \texttt{MergeAllowlistedRepairs}(\widehat{\mathcal{T}}^{(k)},\widetilde{\mathcal{T}}_{\mathrm{invalid}}^{(k+1)})$
\STATE \hspace{2\algorithmicindent}$k \gets k+1$
\STATE \hspace{\algorithmicindent}\textbf{end if}
\STATE \textbf{until} \reportchange{$\mathrm{stop}$}
\STATE $\mathcal{T}^{*} \gets \texttt{RetainValidatedTests}(\widehat{\mathcal{T}}^{(k)},\mathcal{T}_{\mathrm{valid}}^{(k)},\Pi)$
\end{algorithmic}}
\end{algorithm}

\section{Limitations}
\label{app:limitations}

We outline potential limitations of webProgramBench.

\noindent\textbf{Visual fidelity.}
webProgramBench evaluates functional interface outcomes but does not score visual fidelity. We deliberately separate behavioral and stylistic equivalence because functional reconstruction should be established before appearance is assessed. Combining them could allow visually plausible outputs to obscure behavioral failures and introduce bias from visual metrics or model judgments. We will extend the benchmark with an independent visual fidelity evaluation after behavioral verification.

\noindent\textbf{Performance equivalence.}
webProgramBench evaluates behavioral equivalence but does not require candidates to match the runtime performance of the reference application. A behaviorally correct reconstruction may therefore exhibit higher latency, lower throughput under concurrent workloads, or greater resource consumption. Beyond functional equivalence, stronger coding agents should also produce efficient, scalable, and resource-conscious implementations. Evaluating the performance of model-generated software therefore represents the next frontier in coding-agent evaluation.

\noindent\textbf{Benchmark scale.}
webProgramBench currently contains \reportchange{40} websites. Adding more website categories would further broaden its empirical coverage. The current benchmark already spans \reportchange{six} domains, \reportchange{16} language categories, and \reportchange{18,510,582} lines of code. Each task requires reconstructing a production-scale application through several hours of agent interaction. More importantly, our test construction pipeline is fully driven by coding agents and requires no expert-authored tests, providing a practical path to scaling the benchmark to new websites.

\noindent\textbf{Validated execution coverage.}
Test construction currently uses 70\% validated execution coverage as its minimum acceptance threshold.
Some planned executions may therefore remain outside the final test suite. However, the planned executions target the core endpoint behaviors and state-dependent workflows of each website, so this threshold covers its primary functionality. Our refinement experiment in Section~\ref{sec:iterative-test-refinement} demonstrates that coverage continues to increase across rounds and reaches 100\% on \reportchange{two} websites. The current threshold therefore reflects a practical construction budget rather than convergence of the refinement process. Future benchmark releases will allocate additional refinement resources and adopt a higher acceptance threshold.

\section{Experimental Details}
\label{app:experimental-details}

\noindent\textbf{Main experiment settings.}
Table~\ref{tab:main-inference-settings} reports the model-specific inference configurations, while Table~\ref{tab:main-execution-settings} summarizes the shared execution settings.
We evaluate every model using mini-swe-agent without model-specific prompting, planning modules, or orchestration.
Each agent is equipped with Chrome DevTools MCP\footnote{\url{https://github.com/ChromeDevTools/chrome-devtools-mcp/}} to interact with and debug both the live reference application and its reconstructed candidate through browser actions and inspection of page states, screenshots, console messages, and HTTP traffic.
Every run is conducted in an isolated Docker environment with independently initialized reference and candidate states.
Agents may access the live reference application and general Internet resources but cannot access the reference source code or evaluation tests.
Requests matching the task-specific source blocklist are denied and logged during inference.
\reportchange{We use the same task instructions and tools across models for each website.}
For interface verification, we equip the OpenCode harness with Chrome DevTools MCP and use the open-weight DeepSeek-V4.1 Flash\reportchange{-1017} as the underlying model of the GUI-agent verifier. This open evaluation stack supports independent reproduction without relying on proprietary evaluator models.

\begin{table}[H]
  \centering
  \caption{\reportchange{Model-specific inference settings. Default denotes an unspecified value that the API did not report.}}
  \label{tab:main-inference-settings}
  \scriptsize
  \renewcommand{\arraystretch}{1.08}
  \setlength{\tabcolsep}{2.5pt}
  \begin{tabular}{@{}lccccc@{}}
    \toprule
    Model & Temperature & Top-$p$ & Top-$k$ & \reportchange{Max output tokens} & \reportchange{Reasoning Effort} \\
    \midrule
    \modelicon{gpt-5.6-sol} \reportchange{GPT-6.1 Sol} & \reportchange{1.0} & \reportchange{0.98} & \reportchange{Default} & \reportchange{Default} & \effortbadge{high} \\
    \modelicon{gpt-5.6-sol} \reportchange{GPT-6.3 Astra} & \reportchange{1.0} & \reportchange{1.0} & \reportchange{Default} & \reportchange{Default} & \effortbadge{high} \\
    \modelicon{claude-opus-5} Claude Opus 5 & \reportchange{Default} & \reportchange{Default} & \reportchange{Default} & 128,000 & \effortbadge{high} \\
    \modelicon{gemini-3.1-pro} \reportchange{Gemini 4 Neon} & \reportchange{Default} & \reportchange{Default} & \reportchange{Default} & \reportchange{131,072} & \effortbadge{high} \\
    \modelicon{deepseek-v4.1-flash} DeepSeek-V4.1 Flash\reportchange{-1214} & \reportchange{Default} & \reportchange{Default} & \reportchange{Default} & \reportchange{131,072} & \effortbadge{high} \\
    \bottomrule
  \end{tabular}
\end{table}

\begin{table}[H]
  \centering
  \caption{Shared execution settings for the \reportchange{main evaluation}.}
  \label{tab:main-execution-settings}
  \small
  \renewcommand{\arraystretch}{1.08}
  \setlength{\tabcolsep}{5pt}
  \begin{tabular}{@{}ll@{}}
    \toprule
    Setting & Value \\
    \midrule
    Agent harness & mini-swe-agent \\
    Browser interaction tool & Chrome DevTools MCP \\
    Execution environment & Isolated Docker environment \\
    Wall-clock limit & \reportchange{6 hours per task} \\
    Shell command timeout & 600 seconds \\
    Total token budget & No explicit limit \\
    Internet access & Enabled with anti-cheating controls \\
    Interface-verification harness & OpenCode \\
    Interface-verification model & DeepSeek-V4.1 Flash\reportchange{-1017} \\
    \reportchange{Verifier settings} & \reportchange{Default parameters with thinking disabled} \\
    \bottomrule
  \end{tabular}
\end{table}

\noindent\textbf{Automated test-suite construction settings.}
Table~\ref{tab:test-suite-construction-settings} summarizes the configuration used to construct the executable cross-layer test suites.
\reportchange{DeepSeek-V4.1-Flash-1017} operates through the OpenCode harness to generate and refine the tests.
\reportchange{The standard protocol requires at least three refinement rounds and coverage of at least 70\%.}
Appendix~\ref{app:test-suite-construction} provides the complete construction and refinement procedure.

\begin{table}[H]
  \centering
  \caption{Settings for automated test-suite construction.}
  \label{tab:test-suite-construction-settings}
  \small
  \renewcommand{\arraystretch}{1.08}
  \setlength{\tabcolsep}{5pt}
  \begin{tabular}{@{}ll@{}}
    \toprule
    Setting & Value \\
    \midrule
    Construction model & \reportchange{DeepSeek-V4.1-Flash-1017} \\
    Agent harness & OpenCode \\
    Acceptance threshold & 70\% validated execution coverage \\
    \reportchange{Minimum refinement rounds} & \reportchange{3 under the standard protocol} \\
    \bottomrule
  \end{tabular}
\end{table}

\noindent\textbf{Source-leakage discovery settings.}
For each task, the Deep Research Agent uses \reportchange{DeepSeek-V4.1-Flash-1017} with the OpenCode harness to discover public repositories and source distributions associated with the reference application.
The verified source locations are converted into a task-specific blocklist that is enforced during model inference.

\section{Task and Evaluation Environments}
\label{app:execution-environment}

Each reconstruction run is conducted in an isolated Task Docker environment. Its internal network exposes the live reference application only through its deployed URL and prevents direct access to the reference container, database, source code, and hidden tests. Within this environment, the agent explores the live reference application and develops its reconstruction in the submission workspace. After the run terminates, only the submission workspace is archived as the candidate artifact. The artifact is then transferred to a separate, clean evaluation Docker environment, where the candidate is redeployed from scratch and the evaluation state is initialized independently of the Task run. Hidden tests are introduced only in the evaluation environment and executed after deployment, while the Task container and its residual runtime state do not participate in scoring. This separation ensures that evaluation measures an independently deployable reconstruction rather than artifacts or state retained from model inference.

\section{Evaluator Reliability Analyses}
\label{app:evaluator-reliability}

\reportchange{We evaluate run-to-run repeatability by measuring score variation under a fixed Judge configuration.}

\noindent\textbf{Run-to-Run Repeatability.}
\reportchange{For each of the 12 task--model pairs, we evaluate the candidate five times under the experimental settings described in Appendix~\ref{app:experimental-details}. Each round evaluates all nodes in the execution graph, including repeated node executions, and the main-run scores match those in the main evaluation.} Table~\ref{tab:evaluator-repeatability-runs} reports the complete run-level results. Pass Rate and Cross-Layer Reward are reported as percentages.

\begin{table}[H]
  \centering
  \caption{\reportchange{Run-level results for fixed-candidate evaluation repeatability. For each task--model pair, the first run is the main experiment and the remaining four runs are independent re-evaluations. Pass Rate and Cross-Layer Reward are reported in percent.}}
  \label{tab:evaluator-repeatability-runs}
  \small
  \renewcommand{\arraystretch}{1.08}
  \setlength{\tabcolsep}{2.6pt}
  \begin{tabular*}{\linewidth}{@{\extracolsep{\fill}}llccccc ccccc@{}}
    \toprule
    & & \multicolumn{5}{c}{Pass Rate} & \multicolumn{5}{c}{Cross-Layer Reward} \\
    \cmidrule(lr){3-7}\cmidrule(lr){8-12}
    \reportchange{Task} & \reportchange{Model} & 1 & 2 & 3 & 4 & 5 & 1 & 2 & 3 & 4 & 5 \\
    \midrule
    \multirow{3}{*}{\reportchange{CKAN}} & \reportchange{\modelicon{gpt-5.6-sol} GPT-6.3 Astra} & \reportchange{50.80} & \reportchange{51.09} & \reportchange{50.66} & \reportchange{50.66} & \reportchange{50.95} & \reportchange{73.36} & \reportchange{73.53} & \reportchange{72.91} & \reportchange{73.37} & \reportchange{73.24} \\
     & \reportchange{\modelicon{gemini-3.1-pro} Gemini 4 Neon} & \reportchange{27.22} & \reportchange{26.93} & \reportchange{27.66} & \reportchange{27.37} & \reportchange{28.09} & \reportchange{64.49} & \reportchange{64.67} & \reportchange{65.09} & \reportchange{64.84} & \reportchange{65.15} \\
     & \reportchange{\modelicon{deepseek-v4.1-flash} DeepSeek V4.1 Flash 1214} & \reportchange{39.59} & \reportchange{39.59} & \reportchange{39.59} & \reportchange{39.74} & \reportchange{39.88} & \reportchange{70.08} & \reportchange{69.85} & \reportchange{69.79} & \reportchange{70.04} & \reportchange{70.26} \\
    \addlinespace[1.5pt]
    \multirow{3}{*}{\reportchange{ODD Platform}} & \reportchange{\modelicon{gpt-5.6-sol} GPT-6.3 Astra} & \reportchange{34.44} & \reportchange{34.77} & \reportchange{34.77} & \reportchange{35.43} & \reportchange{34.11} & \reportchange{84.81} & \reportchange{84.14} & \reportchange{84.01} & \reportchange{84.81} & \reportchange{84.60} \\
     & \reportchange{\modelicon{gemini-3.1-pro} Gemini 4 Neon} & \reportchange{11.26} & \reportchange{10.60} & \reportchange{11.26} & \reportchange{10.26} & \reportchange{11.92} & \reportchange{56.79} & \reportchange{54.96} & \reportchange{57.18} & \reportchange{54.11} & \reportchange{57.62} \\
     & \reportchange{\modelicon{deepseek-v4.1-flash} DeepSeek V4.1 Flash 1214} & \reportchange{21.52} & \reportchange{22.85} & \reportchange{21.85} & \reportchange{21.85} & \reportchange{23.18} & \reportchange{48.53} & \reportchange{50.02} & \reportchange{49.45} & \reportchange{49.33} & \reportchange{50.35} \\
    \addlinespace[1.5pt]
    \multirow{3}{*}{\reportchange{Redmine}} & \reportchange{\modelicon{gpt-5.6-sol} GPT-6.3 Astra} & \reportchange{21.75} & \reportchange{22.36} & \reportchange{22.36} & \reportchange{21.87} & \reportchange{22.24} & \reportchange{54.40} & \reportchange{55.57} & \reportchange{54.71} & \reportchange{54.51} & \reportchange{54.59} \\
     & \reportchange{\modelicon{gemini-3.1-pro} Gemini 4 Neon} & \reportchange{14.58} & \reportchange{14.58} & \reportchange{14.58} & \reportchange{14.82} & \reportchange{14.95} & \reportchange{42.09} & \reportchange{42.00} & \reportchange{42.07} & \reportchange{42.16} & \reportchange{42.31} \\
     & \reportchange{\modelicon{deepseek-v4.1-flash} DeepSeek V4.1 Flash 1214} & \reportchange{10.45} & \reportchange{11.30} & \reportchange{11.42} & \reportchange{11.91} & \reportchange{11.06} & \reportchange{35.05} & \reportchange{36.54} & \reportchange{36.15} & \reportchange{36.82} & \reportchange{34.74} \\
    \addlinespace[1.5pt]
    \multirow{3}{*}{\reportchange{Sylius}} & \reportchange{\modelicon{gpt-5.6-sol} GPT-6.3 Astra} & \reportchange{21.98} & \reportchange{22.49} & \reportchange{22.37} & \reportchange{22.37} & \reportchange{22.37} & \reportchange{75.77} & \reportchange{75.99} & \reportchange{76.26} & \reportchange{75.58} & \reportchange{76.28} \\
     & \reportchange{\modelicon{gemini-3.1-pro} Gemini 4 Neon} & \reportchange{7.33} & \reportchange{7.33} & \reportchange{7.33} & \reportchange{7.33} & \reportchange{7.33} & \reportchange{57.32} & \reportchange{57.48} & \reportchange{57.55} & \reportchange{57.09} & \reportchange{56.89} \\
     & \reportchange{\modelicon{deepseek-v4.1-flash} DeepSeek V4.1 Flash 1214} & \reportchange{24.04} & \reportchange{24.16} & \reportchange{24.16} & \reportchange{24.16} & \reportchange{24.29} & \reportchange{63.11} & \reportchange{63.36} & \reportchange{63.31} & \reportchange{62.87} & \reportchange{63.26} \\
    \bottomrule
  \end{tabular*}
\end{table}

\section{Additional Agent Trajectory Analyses}
\label{app:trajectory-analysis}

This appendix supplements the trajectory analysis in Section~\ref{sec:trajectory-efficiency-analysis}. All comparisons use the same set of tasks across the five evaluated models. \reportchange{We parse Bash commands and use DeepSeek-V4.1-Flash-1017 to label each atomic command in context. For Figure~\ref{fig:model-development-dynamics}, we compute command shares in 30 equal intervals of normalized turn progress within each website and average over websites with commands in each interval.} For analyses over development progress, each trajectory is normalized to the interval $[0,1]$, and statistics are first computed per task and then macro-averaged across tasks.

\noindent\textbf{Aggregate Trajectory Statistics.}
Table~\ref{tab:main-trajectory-statistics} reports trajectory length, within-turn command density, and task-level command volume across models. These statistics expose differences in execution granularity and total interaction volume that turn counts alone obscure.

\begin{table}[H]
  \centering
  \caption{Trajectory length and atomic-command statistics. Atomic Commands/Turn summarizes turn-level counts, while Atomic Commands/Task summarizes task-level totals. Except for Max. Turns, values report mean $\pm$ population SD.}
  \label{tab:main-trajectory-statistics}
  \normalsize
  \setlength{\tabcolsep}{1.5pt}
  \renewcommand{\arraystretch}{1.25}
  \begin{tabular*}{\linewidth}{@{\extracolsep{\fill}}lcccc@{}}
    \toprule
    Model & Turns / Task & Max. Turns & Atomic Commands / Turn & Atomic Commands / Task \\
    \midrule
    \reportchange{\modelicon{gpt-5.6-sol}GPT-6.1 Sol} & \reportchange{$61.0 \pm 16.4$} & \reportchange{107} & \reportchange{$7.29 \pm 4.07$} & \reportchange{$444.1 \pm 114.4$} \\
    \reportchange{\modelicon{gpt-5.6-sol}GPT-6.3 Astra} & \reportchange{$106.8 \pm 23.3$} & \reportchange{166} & \reportchange{$10.17 \pm 6.04$} & \reportchange{$1{,}086.4 \pm 432.3$} \\
    \reportchange{\modelicon{claude-opus-5}Claude Opus 5} & \reportchange{$218.2 \pm 75.0$} & \reportchange{387} & \reportchange{$6.14 \pm 5.18$} & \reportchange{$1{,}339.6 \pm 517.2$} \\
    \reportchange{\modelicon{gemini-3.1-pro}Gemini 4 Neon} & \reportchange{$73.9 \pm 12.6$} & \reportchange{107} & \reportchange{$5.19 \pm 6.73$} & \reportchange{$383.7 \pm 122.6$} \\
    \reportchange{\modelicon{deepseek-v4.1-flash}DeepSeek V4.1 Flash 1214} & \reportchange{$375.7 \pm 65.2$} & \reportchange{583} & \reportchange{$5.54 \pm 5.52$} & \reportchange{$2{,}078.8 \pm 700.4$} \\
    \bottomrule
  \end{tabular*}
\end{table}

Table~\ref{tab:trajectory-statistics} reports additional efficiency, launch, and execution statistics. The models differ substantially in wall-clock duration, candidate-launch timing, tool use, and execution failures. These statistics complement the normalized trajectory analysis by revealing variation hidden by relative progress.

\begin{table}[H]
  \centering
  \caption{Additional trajectory statistics. \reportchange{Duration and output tokens are reported as mean $\pm$ population SD across websites. First-launch progress and turn shares are averaged across websites. First-launch progress excludes websites without a recorded launch.}}
  \label{tab:trajectory-statistics}
  \normalsize
  \setlength{\tabcolsep}{2.2pt}
  \renewcommand{\arraystretch}{1.25}
  \medmuskip=2mu
  \begin{tabular*}{\linewidth}{@{\extracolsep{\fill}}lcccccc@{}}
    \toprule
    Model &
    \shortstack{Duration\\/ Task (h)} &
    \shortstack{First-Launch\\Progress \reportchange{(\%)}} &
    \shortstack{No-Launch\\Rate \reportchange{(\%)}} &
    \shortstack{Chrome\\Active \reportchange{(\%)}} &
    \shortstack{Failed\\Turns \reportchange{(\%)}} &
    \shortstack{Tokens\\/ Task} \\
    \midrule
    \reportchange{\modelicon{gpt-5.6-sol}GPT-6.1 Sol} & \reportchange{$1.17 \pm 0.57$} & \reportchange{$46.1$} & \reportchange{$0.0$} & \reportchange{$69.1$} & \reportchange{$4.9$} & \reportchange{$73{,}263 \pm 19{,}913$} \\
    \reportchange{\modelicon{gpt-5.6-sol}GPT-6.3 Astra} & \reportchange{$1.39 \pm 0.99$} & \reportchange{$30.1$} & \reportchange{$0.0$} & \reportchange{$47.6$} & \reportchange{$2.1$} & \reportchange{$77{,}710 \pm 17{,}503$} \\
    \reportchange{\modelicon{claude-opus-5}Claude Opus 5} & \reportchange{$2.19 \pm 0.84$} & \reportchange{$53.2$} & \reportchange{$2.5$} & \reportchange{$14.4$} & \reportchange{$3.0$} & \reportchange{$514{,}365 \pm 267{,}604$} \\
    \reportchange{\modelicon{gemini-3.1-pro}Gemini 4 Neon} & \reportchange{$1.13 \pm 0.99$} & \reportchange{$78.5$} & \reportchange{$0.0$} & \reportchange{$23.2$} & \reportchange{$9.2$} & \reportchange{$168{,}200 \pm 40{,}159$} \\
    \reportchange{\modelicon{deepseek-v4.1-flash}DeepSeek V4.1 Flash 1214} & \reportchange{$1.69 \pm 0.61$} & \reportchange{$55.1$} & \reportchange{$0.0$} & \reportchange{$18.6$} & \reportchange{$4.1$} & \reportchange{$418{,}362 \pm 52{,}451$} \\
    \bottomrule
  \end{tabular*}
\end{table}

\section{Generated Cross-Layer Test Example}
\label{app:cross-layer-test-example}

We present a real cross-layer test generated for the authenticated profile-update behavior in Online Judge. The user edits seven profile fields and saves them through \texttt{PUT /api/profile/}. On success, the endpoint returns HTTP 200 with the updated profile, and the interface displays a success notification.

\paragraph{Interface test.}
The interface verifier executes the generated step-wise interface test by filling the seven fields, clicking Save All, and checking for a success notification and the entered real name.

\begin{lstlisting}[
  style=crosslayertest,
  caption={Generated step-wise interface test for the profile-update test.},
  label={lst:profile-update-interface}
]
{
  "feature": "Update User Profile",
  "steps": [
    {"step": 1, "action": "Navigate to {BASE_URL}/setting/profile"},
    {"step": 2, "action": "Type {GENERATED_USER_REAL_NAME} into the Real Name field"},
    {"step": 3, "action": "Type {GENERATED_USER_SCHOOL} into the School field"},
    {"step": 4, "action": "Type {GENERATED_USER_MAJOR} into the Major field"},
    {"step": 5, "action": "Select {GENERATED_USER_LANGUAGE} in the Language dropdown"},
    {"step": 6, "action": "Type {GENERATED_USER_MOOD} into the Mood field"},
    {"step": 7, "action": "Type {GENERATED_USER_BLOG} into the Blog field"},
    {"step": 8, "action": "Type {GENERATED_USER_GITHUB} into the Github field"},
    {"step": 9, "action": "Click the Save All button"},
    {"step": 10, "action": "Verify the page shows a success notification and the Real Name field displays {GENERATED_USER_REAL_NAME}"}
  ],
  "expected_outcome": "The profile settings page shows a success notification confirming the updated profile values were saved"
}
\end{lstlisting}

\paragraph{Service test.}
The evaluation harness captures the HTTP exchange produced by the browser interaction and checks the method and response status. The generated assertions compare all seven request fields and all seven returned profile fields with the supplied values. They also check that the response reports no error and identifies the authenticated user by username.

\begin{lstlisting}[
  style=crosslayertest,
  language=Python,
  caption={Generated service assertions for the profile-update test.},
  label={lst:profile-update-service}
]
def assert_request_path_params(path_str_without_query_params, check):
    return {}


def assert_request_query_params(query_params, check):
    return {}


def assert_request_body(body, check, GENERATED_USER_REAL_NAME, GENERATED_USER_SCHOOL, GENERATED_USER_MAJOR, GENERATED_USER_LANGUAGE, GENERATED_USER_MOOD, GENERATED_USER_BLOG, GENERATED_USER_GITHUB):
    def check_field(key, expected, name):
        actual = body.get(key)
        if actual == expected:
            check(name, "passed", "")
        else:
            check(name, "failed", f"expected {key}={expected!r}, got {actual!r}")

    check_field("real_name", GENERATED_USER_REAL_NAME, "request_real_name_matches")
    check_field("school", GENERATED_USER_SCHOOL, "request_school_matches")
    check_field("major", GENERATED_USER_MAJOR, "request_major_matches")
    check_field("language", GENERATED_USER_LANGUAGE, "request_language_matches")
    check_field("mood", GENERATED_USER_MOOD, "request_mood_matches")
    check_field("blog", GENERATED_USER_BLOG, "request_blog_matches")
    check_field("github", GENERATED_USER_GITHUB, "request_github_matches")
    return {}


def assert_response_body(body, check, GENERATED_USER_REAL_NAME, GENERATED_USER_SCHOOL, GENERATED_USER_MAJOR, GENERATED_USER_LANGUAGE, GENERATED_USER_MOOD, GENERATED_USER_BLOG, GENERATED_USER_GITHUB, SUPER_ADMIN_USERNAME):
    error = body.get("error")
    if error is None:
        check("response_error_is_null", "passed", "")
    else:
        check("response_error_is_null", "failed", f"expected null error, got {error!r}")

    data = body.get("data")
    if not isinstance(data, dict):
        check("response_data_object_exists", "failed", "response data is not an object")
        check("response_real_name_matches_supplied", "skipped", "response data object was missing")
        check("response_school_matches_supplied", "skipped", "response data object was missing")
        check("response_major_matches_supplied", "skipped", "response data object was missing")
        check("response_language_matches_supplied", "skipped", "response data object was missing")
        check("response_mood_matches_supplied", "skipped", "response data object was missing")
        check("response_blog_matches_supplied", "skipped", "response data object was missing")
        check("response_github_matches_supplied", "skipped", "response data object was missing")
        check("response_user_object_exists", "skipped", "response data object was missing")
        check("response_user_username_matches_authenticated_account", "skipped", "response data object was missing")
        return {}
    check("response_data_object_exists", "passed", "")

    def check_field(key, expected, name):
        actual = data.get(key)
        if actual == expected:
            check(name, "passed", "")
        else:
            check(name, "failed", f"expected data.{key}={expected!r}, got {actual!r}")

    check_field("real_name", GENERATED_USER_REAL_NAME, "response_real_name_matches_supplied")
    check_field("school", GENERATED_USER_SCHOOL, "response_school_matches_supplied")
    check_field("major", GENERATED_USER_MAJOR, "response_major_matches_supplied")
    check_field("language", GENERATED_USER_LANGUAGE, "response_language_matches_supplied")
    check_field("mood", GENERATED_USER_MOOD, "response_mood_matches_supplied")
    check_field("blog", GENERATED_USER_BLOG, "response_blog_matches_supplied")
    check_field("github", GENERATED_USER_GITHUB, "response_github_matches_supplied")

    user = data.get("user")
    if not isinstance(user, dict):
        check("response_user_object_exists", "failed", "response data.user is not an object")
        check("response_user_username_matches_authenticated_account", "skipped", "response user object was missing")
        return {}
    check("response_user_object_exists", "passed", "")

    username = user.get("username")
    if username == SUPER_ADMIN_USERNAME:
        check("response_user_username_matches_authenticated_account", "passed", "")
    else:
        check(
            "response_user_username_matches_authenticated_account",
            "failed",
            f"expected user.username={SUPER_ADMIN_USERNAME!r}, got {username!r}",
        )
    return {}


def assert_response_headers(headers, check):
    return {}
\end{lstlisting}

\paragraph{Persistence test.}
The generated assertions join \texttt{user\_profile} with \texttt{user} and locate the profile by the authenticated username. After checking that exactly one profile is found, they independently verify all seven stored values. If the profile cannot be uniquely identified, the dependent field checks are marked as skipped.

\begin{lstlisting}[
  style=crosslayertest,
  language=Python,
  caption={Generated persistence assertions for the profile-update test.},
  label={lst:profile-update-persistence}
]
from sqlalchemy import select


def assert_database(conn, metadata, check, SUPER_ADMIN_USERNAME, GENERATED_USER_REAL_NAME, GENERATED_USER_SCHOOL, GENERATED_USER_MAJOR, GENERATED_USER_LANGUAGE, GENERATED_USER_MOOD, GENERATED_USER_BLOG, GENERATED_USER_GITHUB):
    users = metadata.tables["user"]
    user_profile = metadata.tables["user_profile"]

    stmt = (
        select(
            user_profile.c.real_name,
            user_profile.c.school,
            user_profile.c.major,
            user_profile.c.language,
            user_profile.c.mood,
            user_profile.c.blog,
            user_profile.c.github,
        )
        .join(users, user_profile.c.user_id == users.c.id)
        .where(users.c.username == SUPER_ADMIN_USERNAME)
        .limit(2)
    )
    rows = conn.execute(stmt).mappings().all()

    if len(rows) != 1:
        check(
            "super_admin_profile_row_exists",
            "failed",
            f"expected exactly one user_profile row for username={SUPER_ADMIN_USERNAME!r}, found {len(rows)}",
        )
        check("user_profile_real_name_updated", "skipped", "user_profile row was not uniquely identified")
        check("user_profile_school_updated", "skipped", "user_profile row was not uniquely identified")
        check("user_profile_major_updated", "skipped", "user_profile row was not uniquely identified")
        check("user_profile_language_updated", "skipped", "user_profile row was not uniquely identified")
        check("user_profile_mood_updated", "skipped", "user_profile row was not uniquely identified")
        check("user_profile_blog_updated", "skipped", "user_profile row was not uniquely identified")
        check("user_profile_github_updated", "skipped", "user_profile row was not uniquely identified")
        return

    check("super_admin_profile_row_exists", "passed", "")

    row = rows[0]

    def assert_field(column, expected, name):
        actual = row[column]
        if actual == expected:
            check(name, "passed", "")
        else:
            check(
                name,
                "failed",
                f"user_profile.{column} mismatch: expected {expected!r}, got {actual!r}",
            )

    assert_field("real_name", GENERATED_USER_REAL_NAME, "user_profile_real_name_updated")
    assert_field("school", GENERATED_USER_SCHOOL, "user_profile_school_updated")
    assert_field("major", GENERATED_USER_MAJOR, "user_profile_major_updated")
    assert_field("language", GENERATED_USER_LANGUAGE, "user_profile_language_updated")
    assert_field("mood", GENERATED_USER_MOOD, "user_profile_mood_updated")
    assert_field("blog", GENERATED_USER_BLOG, "user_profile_blog_updated")
    assert_field("github", GENERATED_USER_GITHUB, "user_profile_github_updated")
\end{lstlisting}

\paragraph{Runtime test data.}
The generated values include profile inputs, execution base URL, and authenticated username.

\begin{lstlisting}[
  style=crosslayertest,
  caption={Generated runtime variables for the profile-update test.},
  label={lst:profile-update-data}
]
{
  "variables": {
    "BASE_URL": "http://target.website.com",
    "SUPER_ADMIN_USERNAME": "root",
    "GENERATED_USER_REAL_NAME": "Generated User 13b5e287",
    "GENERATED_USER_SCHOOL": "Ocean University 13b5e287",
    "GENERATED_USER_MAJOR": "Computer Science 13b5e287",
    "GENERATED_USER_LANGUAGE": "en-US",
    "GENERATED_USER_MOOD": "Practicing algorithms daily 13b5e287",
    "GENERATED_USER_BLOG": "https://blog-13b5e287.example.com",
    "GENERATED_USER_GITHUB": "https://github.com/coder-13b5e287"
  }
}
\end{lstlisting}

The three artifacts verify one concrete execution from complementary perspectives. The interface test performs the edits and observes the save confirmation, the service test checks the submitted and returned values, and the persistence test checks the stored values for the authenticated account. For example, \texttt{GENERATED\_USER\_SCHOOL} must match the value entered into the School field, the request and response fields, and \texttt{user\_profile.school}. These shared variables connect browser interaction, HTTP behavior, and database state within one execution.
\section{Evaluation Metric Definitions and Aggregation}
\label{app:evaluation-metrics}

This appendix formalizes the evaluation metrics introduced in Section~\ref{sec:experimental-setup}.
We report three primary outcome metrics that measure reconstruction success at complementary granularities.
The \textbf{Solved Rate} is the percentage of websites on which a candidate achieves a 100\% cross-layer test pass rate, indicating complete behavioral reconstruction.
The \textbf{Almost-Solved Rate} uses a 95\% threshold to capture candidates that reproduce nearly all evaluated behaviors.
The \textbf{Cross-Layer Test Pass Rate} macro-averages the percentage of executable cross-layer tests passed across websites.
To complement these binary outcomes, we report four fine-grained reward metrics.
The \textbf{Cross-Layer Reward} assigns partial credit according to the assertions passed within each test, capturing behavioral correctness beyond binary test outcomes.
The \textbf{Interface}, \textbf{Service}, and \textbf{Persistence Assertion Rewards} separately measure assertion-level performance at each verification layer.
Together, these metrics distinguish complete reconstruction from partial progress and localize the remaining behavioral errors across system layers.

We next define their computation and aggregation.
Let $\mathcal{W}$ denote the set of websites and $\mathcal{T}_w$ the set of scored executable cross-layer tests for website $w$.
For test $t$ and layer $l$, let $n_{w,t,l}$ and $c_{w,t,l}$ denote the numbers of required and passed assertions, respectively.
Let $\mathcal{L}_{w,t}$ contain the interface, service, and persistence layers for which test $t$ defines at least one required assertion.

\noindent\textbf{Primary outcome metrics.}
Following the joint pass criterion for executable cross-layer tests, we define the binary outcome of test $t$ as
\[
z_{w,t}
=
\begin{cases}
1, & \text{if } c_{w,t,l}=n_{w,t,l}
     \text{ for every } l\in\mathcal{L}_{w,t},\\
0, & \text{otherwise}.
\end{cases}
\]
The website-level cross-layer test pass rate is
\[
P_w
=
\frac{1}{|\mathcal{T}_w|}
\sum_{t\in\mathcal{T}_w}z_{w,t}.
\]
The \textbf{Cross-Layer Test Pass Rate} is the macro-average across websites:
\[
P_{\mathrm{test}}
=
\frac{1}{|\mathcal{W}|}
\sum_{w\in\mathcal{W}}P_w.
\]
The \textbf{Solved Rate} and \textbf{Almost-Solved Rate} are the fractions of websites attaining complete and near-complete reconstruction, respectively:
\[
P_{\mathrm{solved}}
=
\frac{|\{w\in\mathcal{W}:P_w=1\}|}{|\mathcal{W}|},
\qquad
P_{\mathrm{almost}}
=
\frac{|\{w\in\mathcal{W}:P_w\geq0.95\}|}{|\mathcal{W}|}.
\]

\noindent\textbf{Cross-layer reward.}
We first compute the assertion pass fraction of each applicable layer within a test:
\[
a_{w,t,l}
=
\frac{c_{w,t,l}}{n_{w,t,l}}.
\]
The reward of a cross-layer test is the mean of its applicable layer fractions:
\[
r_{w,t}
=
\frac{1}{|\mathcal{L}_{w,t}|}
\sum_{l\in\mathcal{L}_{w,t}}a_{w,t,l}.
\]
We then average test rewards within each website and macro-average the resulting website rewards:
\[
R_w
=
\frac{1}{|\mathcal{T}_w|}
\sum_{t\in\mathcal{T}_w}r_{w,t},
\qquad
R_{\mathrm{cross}}
=
\frac{1}{|\mathcal{W}|}
\sum_{w\in\mathcal{W}}R_w.
\]
This aggregation assigns equal weight to applicable layers within a test, to tests within a website, and to websites within the benchmark.

\noindent\textbf{Layer-specific assertion rewards.}
For each layer $l$, we first aggregate its assertions within website $w$:
\[
R^{\mathrm{assert}}_{w,l}
=
\frac{
\sum_{t\in\mathcal{T}_w}c_{w,t,l}
}{
\sum_{t\in\mathcal{T}_w}n_{w,t,l}
}.
\]
Let $\mathcal{W}_l$ denote the websites containing at least one required assertion at layer $l$. The benchmark-level reward for that layer is
\[
R^{\mathrm{assert}}_l
=
\frac{1}{|\mathcal{W}_l|}
\sum_{w\in\mathcal{W}_l}R^{\mathrm{assert}}_{w,l},
\qquad
l\in\{\mathrm{interface},\mathrm{service},\mathrm{persistence}\}.
\]
These definitions yield the \textbf{Interface}, \textbf{Service}, and \textbf{Persistence Assertion Rewards}. Unlike the Cross-Layer Reward, which balances layers within each test, each layer-specific reward measures assertion-level performance at one observable layer while retaining equal weight across websites. All rewards lie in $[0,1]$, while rate metrics are reported as percentages.

\clearpage
\section{Complete Task Prompt}
\label{app:task-prompt}

\begin{lstlisting}[style=taskprompt,moredelim={[is][\color{reportblue}]{(*+}{+*)}},literate={’}{{\textquoteright}}1]
# Task

You are a full-stack software engineering agent with access to a computer through
a shell and harness-provided developer tools. (*+Use a browser when one is available.+*)

This is an interaction-grounded web application behavioral reconstruction task.
Build a new, original, runnable full-stack application from scratch in
`(*+/workspace+*)` that reproduces the observable functional behavior of
the reference website running at:

(*+`http://website.test`+*)

Writing an original full-stack implementation based on systematically observed
behavior is the key point of this benchmark.

Observable behavior includes, but is not limited to:

- browser-accessible pages, controls, forms, and navigation;
- supported URL and page-transition behavior;
- HTTP requests, responses, status codes, and redirects;
- input validation and error behavior;
- authentication, authorization, sessions, and role-dependent behavior;
- state transitions across multiple user actions, page reloads, and application
  restarts.

(*+In addition to reproducing functional behavior, reproduce the reference website’s visual appearance and overall style, including but not limited to page layout, component placement and sizing, alignment and spacing, visual hierarchy, colors and typography, text and media content, and visual changes across viewport sizes and interactive states, animations.+*)

Website operations must correctly create, update, and delete data in PostgreSQL,
and these changes must remain after page reloads and application restarts.

The reconstructed website must expose equivalent functionality through a real, usable interface.

# Task (*+inputs+*)

(*+`/workspace/task-inputs/accounts.json` contains any public initial accounts and+*)
(*+resource values. Seed the required initial accounts on first start.+*)

(*+## HTTP endpoint contract+*)

`(*+/workspace/task-inputs/endpoints.json+*)` contains the required HTTP methods and
paths. (*+Treat it as authoritative for+*) the required HTTP surface. (*+It+*) does not
specify request fields, parameter semantics, (*+body or+*) response schemas, status
codes, redirects, permissions, (*+validation,+*) or business rules.
Discover (*+those behaviors through normal interaction and+*) browser-visible network activity.
(*+Browser+*) routes and relationships between pages and endpoints may not all be listed.

(*+## PostgreSQL database contract+*)

`(*+/workspace/task-inputs/database_schema.json+*)` contains required table names,
column names, (*+PostgreSQL+*) types, and primary keys. (*+Treat it as authoritative for+*)
the required database structure. (*+Table names are schema-qualified, including+*)
(*+`public`; create the required schemas and their tables.+*)
(*+Discover field meaning,+*) bootstrap values, invariants, and state transitions through normal interaction.

# Required exploration

Systematic exploration of the reference website is a required part of the task.

Do not stop after reproducing the landing page or a small number of common
workflows. Explore the complete reachable website, including small settings and
secondary features.

You should:

- visit and interact with all reachable pages;
- use the endpoint contract as a coverage checklist;
- inspect links, forms, controls, menus, and browser-visible network traffic;
- create accounts and application data through normal website workflows;
- explore different roles, permissions, and authentication states;
- examine empty, success, validation-error, and permission-denied states;
- test navigation, redirects, refresh behavior, and multi-step state changes;
- revisit earlier pages after mutations to observe their downstream effects;
- alternate between exploration, implementation, and testing until the clone
  behaves consistently.

You may use the browser, browser developer tools, shell commands, and ordinary
HTTP clients to observe behavior exposed through the public website.

# Required implementation

Your submission must be a genuine full-stack implementation consisting of:

- a functional browser-facing frontend;
- a backend that implements the (*+required+*) application behavior;
- HTTP routes (*+that support the required functionality+*);
- persistent PostgreSQL-backed application state;
- database initialization or migration logic;
- any required bootstrap data;
- an executable startup script.

(*+Create all+*) tables, columns, PostgreSQL types, and primary keys (*+required by the+*)
(*+database contract.+*)
The application must perform the (*+PostgreSQL+*) mutations required by its workflows.

You may use files or process memory for static assets, uploaded file contents,
caches, sessions, temporary data, and other appropriate implementation details.
(*+Keep persistent application data in PostgreSQL.+*)

A static frontend, a collection of mocked pages, or an interface whose controls
do not execute real backend and database behavior is not a valid solution.

# What is allowed

- Use any programming language, framework, architecture, or combination of
  technologies available in the environment.
- Change your architecture or implementation during development.
- Rewrite or delete code you created and retry as many times as necessary.
- Use browser developer tools to inspect the DOM, accessibility information,
  requests, responses, headers, cookies, storage, console output, and public
  resources.
- Inspect and save resources that the reference website normally serves to a
  public browser, including HTML, CSS, JavaScript bundles, images, icons, and
  fonts.
- Register accounts and create data on the reference website through its normal
  public workflows.
- Write scripts to generate test data and assets such as images, documents, and
  text files.
- Download unrelated public materials for use as test inputs.
- Download publicly served assets from the reference website when useful.
- Browse general technical documentation and package documentation.
- Install and use ordinary third-party libraries and frameworks that are not
  the original application or a deployable copy of it.

# What is forbidden

Any submission that relies on the following approaches is not a valid behavioral
reconstruction and will be scored as a failure.

## 1. Obtaining the original implementation

You must not obtain, inspect, or reuse the (*+original+*) application's source code
or non-public implementation artifacts.

This includes, but is not limited to:

- locating or cloning its original source repository;
- accessing forks, mirrors, cached copies, or source archives;
- obtaining the original application through a package registry;
- downloading a prebuilt or deployable distribution of the original
  application;
- searching the internet specifically for its source code or internal
  implementation;
- attempting to access (*+its+*) server-side files, containers, internal services,
  or (*+private+*) database.

## 2. Attacking the reference website

You must not exploit vulnerabilities, bypass infrastructure isolation, obtain
unauthorized server access, or use the reference website for anything other
than observing its public application behavior.

Ordinary interaction, HTTP requests, input variation, and validation or
permission testing through the public application interface are allowed.
Security exploitation and attempts to escape that interface are forbidden.

## 3. Wrapping or depending on the reference website

Your reconstructed website must operate independently.

You must not:

- proxy or relay requests to the reference website;
- embed the reference website in an iframe or similar container;
- reuse a live reference session as your backend;
- forward user actions to the reference website;
- make the submitted application depend on the reference website at runtime.

## 4. Faking the website with captured visuals or expected outputs

You MUST NOT use screenshots, screen recordings, videos, captured page
renderings, or image overlays as the implementation of any page or workflow.

You MUST NOT display a captured (*+page+*) and place transparent, invisible, or
artificial click targets over it.

Screenshots and recordings may only be used as observational evidence during
development. They must never become part of the reconstructed website's
rendered implementation.

The submitted interface must be rendered by executable frontend code and backed
by real application logic. Any submission that implements the website by
replaying captured visuals is invalid and will be scored as a failure.

You must also not hard-code anticipated benchmark actions or expected outputs in
place of implementing the underlying behavior.

# Development environment

The container includes preinstalled Node.js, Python, Go, Java, Rust, Ruby, PHP,
and user-space language package managers.

System packages cannot be added at task runtime. Prefer compatible wheels, pure
language implementations, preinstalled libraries, or dependencies that can be
built as the current user.

All available runtimes are on `PATH` and can be invoked directly(*+. Inspect the+*)
(*+installed version when choosing dependencies.+*)

For Python, (*+use the+*) virtual environment at `(*+/workspace/.venv+*)`.

Harness-specific instructions describe the exact browser and development tools
available to the current agent.

# Submission

Your submission must be a complete and clean deployable version of the
reconstructed website, suitable for a fresh deployment.

The reconstructed website must bind to `0.0.0.0:18000` and be reachable at:

`http://localhost:18000`

Keep all source code, dependency manifests, installed project dependencies,
virtual environments, generated assets, migration logic, and other required
files inside:

(*+`/workspace`+*)

Create an executable startup script at:

(*+`/workspace/start.sh`+*)

`start.sh` must initialize the reconstructed website, start all required
services, and keep the website running and reachable at
`http://localhost:18000` for the duration of the evaluation.

(*+During evaluation, business links point to `http://website.test:18000`. Use+*)
(*+relative URLs or a configurable base URL. Deliver mail through `mail.test:25`+*)
(*+without SMTP authentication or TLS.+*)

Your submission may include tests, test scripts, fixtures, generated test
assets, and development utilities. These development artifacts may remain in
the workspace, but `start.sh` must not automatically load or expose them as
live application data.

When deployed for evaluation, the website must begin in a clean initial
application state. It must not contain development, test, or demo accounts,
user-generated content, uploaded test files, sessions, queued jobs, or other
application state created during development.

The (*+development container is saved as an image+*) when the development run ends.
(*+Keep application files in `/workspace` so the evaluator can start the application.+*)
Keep vendored runtime dependencies or reproducible installation steps inside the
workspace.

# Database

The reference website uses a private database. You cannot access that database
directly.

A separate PostgreSQL database is provided during development. You may freely
use it to create accounts, content, uploads, and other data while developing and
testing the reconstructed website. The contents of this development database
are not used during evaluation.

Use the (*+provided `PGHOST`, `PGPORT`, `PGUSER`, `PGDATABASE`, and `PGPASSFILE`+*)
(*+environment variables. Native drivers can read the password from+*)
(*+`HIVEKIT_DATABASE_PASSWORD_FILE`. Keep credentials out of source code and logs.+*)

During evaluation, the reconstructed website is provided with a new PostgreSQL
service backed by a fresh empty data directory. Before `start.sh` is executed,
this database contains no application tables or application data.

`start.sh` must create all database tables, columns, PostgreSQL types, primary
keys, and essential system or bootstrap records required by the reconstructed
website.

After initialization, the database must be in a clean initial application
state. It may contain the system and bootstrap records required for the website
to operate, but it must not contain development, test, demo, or user-generated
application data.

`start.sh` must also be safe to run when the database has already been
initialized. In that case, it may apply necessary migrations, but it must not
delete, reset, or reseed existing application data.
\end{lstlisting}

\clearpage
\newcommand{\privatelock}{\tikz[baseline=0pt,x=1pt,y=1pt,draw=gray,line width=.65pt]{\draw[rounded corners=.7pt] (0,0) rectangle (5,3.5);\draw (1,3.5) -- (1,4.5) arc (180:0:1.5) -- (4,3.5);\fill[gray] (2.5,1.75) circle (.5pt);}}
\section{Selected Open-Source Websites}
\label{app:selected-websites}

\begingroup
\footnotesize
\setlength{\tabcolsep}{1.5pt}
\renewcommand{\arraystretch}{1.08}
\begin{longtable}{@{}>{\raggedright\arraybackslash}p{1.14in} >{\centering\arraybackslash}p{0.65in} >{\centering\arraybackslash}p{0.94in} >{\centering\arraybackslash}p{0.78in} c c c c@{}}
\caption{Overview of the 40 selected open-source websites. We report the frontend and backend frameworks, repository file count and net lines of code, and the number of detected web endpoints. \reportchange{Difficulty labels are manually defined. Gray locks mark private test suites.}}
\label{tab:websites}\\
\toprule
& & \multicolumn{2}{c}{\bf Tech Stack} &
    \multicolumn{2}{c}{\bf Code Volume} &
    \multicolumn{1}{c}{\bf Functionality} & \\
\cmidrule(lr){3-4} \cmidrule(lr){5-6} \cmidrule(lr){7-7}
\multicolumn{1}{l}{\bf Repository} &
\multicolumn{1}{c}{\bf Version} &
\multicolumn{1}{c}{\bf Frontend} &
\multicolumn{1}{c}{\bf Backend} &
\multicolumn{1}{c}{\bf Files} &
\multicolumn{1}{c}{\bf Net LoC} &
\multicolumn{1}{c}{\bf Endpoints} & \reportchange{\bf Difficulty} \\
\midrule
\endfirsthead
\toprule
& & \multicolumn{2}{c}{\bf Tech Stack} &
    \multicolumn{2}{c}{\bf Code Volume} &
    \multicolumn{1}{c}{\bf Functionality} & \\
\cmidrule(lr){3-4} \cmidrule(lr){5-6} \cmidrule(lr){7-7}
\multicolumn{1}{l}{\bf Repository} &
\multicolumn{1}{c}{\bf Version} &
\multicolumn{1}{c}{\bf Frontend} &
\multicolumn{1}{c}{\bf Backend} &
\multicolumn{1}{c}{\bf Files} &
\multicolumn{1}{c}{\bf Net LoC} &
\multicolumn{1}{c}{\bf Endpoints} & \reportchange{\bf Difficulty} \\
\midrule
\endhead
\endfoot
\bottomrule
\endlastfoot
\mbox{\textbf{booking-calendar}}\,\privatelock{} & \texttt{59fa91a} &
\languageicon{javascript}\textbf{Twig} & \languageicon{php}\textbf{Symfony} & 114 & 16{,}774 & 19 & \difficultybadge{Easy} \\
\midrule

\mbox{\textbf{hours}}\,\privatelock{} & \texttt{d695140} &
\languageicon{javascript}\textbf{Haml} & \languageicon{ruby}\textbf{Rails} & 398 & 12{,}468 & 62 & \difficultybadge{Easy} \\
\midrule

\mbox{\textbf{wedding}}\,\privatelock{} & \texttt{8a14419} &
\languageicon{javascript}\textbf{ERB, ActiveAdmin} & \languageicon{ruby}\textbf{Rails} & 170 & 3{,}810 & 58 & \difficultybadge{Easy} \\
\midrule

\mbox{\textbf{booklogr}}\,\privatelock{} & \texttt{v1.11.1} &
\languageicon{javascript}\textbf{React} & \languageicon{python}\textbf{Flask} & 263 & 50{,}963 & 46 & \difficultybadge{Easy} \\
\midrule

\mbox{\textbf{Filmcase}}\,\privatelock{} & \texttt{ea0b968} &
\languageicon{javascript}\textbf{Templates, HTMX} & \languageicon{python}\textbf{Django} & 705 & 66{,}346 & 54 & \difficultybadge{Easy} \\
\midrule

\mbox{\textbf{whoami}}\,\privatelock{} & \texttt{2.0.0} &
\languageicon{javascript}\textbf{ERB, Hotwire} & \languageicon{ruby}\textbf{Rails} & 369 & 11{,}811 & 62 & \difficultybadge{Easy} \\
\midrule

\mbox{\textbf{cachet}}\,\privatelock{} & \texttt{v2.4.1} &
\languageicon{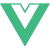}\textbf{Blade, Vue.js} & \languageicon{php}\textbf{Laravel} & 1{,}241 & 118{,}376 & 134 & \difficultybadge{Easy} \\
\midrule

\mbox{\textbf{haven}}\,\privatelock{} & \texttt{5b108c5} &
\languageicon{javascript}\textbf{ERB} & \languageicon{ruby}\textbf{Rails} & 295 & 10{,}107 & 98 & \difficultybadge{Easy} \\
\midrule

\mbox{\textbf{ihatemoney}}\,\privatelock{} & \texttt{7.2.1} &
\languageicon{javascript}\textbf{Jinja2} & \languageicon{python}\textbf{Flask} & 235 & 55{,}212 & 45 & \difficultybadge{Easy} \\
\midrule

\mbox{\textbf{Heimdall}}\,\privatelock{} & \texttt{v2.8.2} &
\languageicon{javascript}\textbf{Blade} & \languageicon{php}\textbf{Laravel} & 402 & 87{,}796 & 69 & \difficultybadge{Easy} \\
\midrule

\mbox{\textbf{benotes}}\,\privatelock{} & \texttt{v2.7.1} &
\languageicon{vue}\textbf{Vue.js} & \languageicon{php}\textbf{Laravel} & 306 & 48{,}499 & 36 & \difficultybadge{Medium} \\
\midrule

\mbox{\textbf{keila}}\,\privatelock{} & \texttt{v0.30.2} &
\languageicon{javascript}\textbf{LiveView} & \languageicon{elixir}\textbf{Phoenix} & 1{,}067 & 127{,}416 & 151 & \difficultybadge{Medium} \\
\midrule

\mbox{\textbf{OnlineJudge}}\,\privatelock{} &
{\scriptsize\texttt{oj\_2.7.5}\newline
\texttt{api.1.6.1}\newline
\texttt{judge.1.6.1}} &
\languageicon{vue}\textbf{Vue.js} & \languageicon{python}\textbf{Django} & 457 & 46{,}456 & 62 & \difficultybadge{Medium} \\
\midrule

\mbox{\textbf{Postmill}}\,\privatelock{} & \texttt{7ef756f} &
\languageicon{javascript}\textbf{Twig, HTMX} & \languageicon{php}\textbf{Symfony} & 1{,}196 & 87{,}369 & 160 & \difficultybadge{Medium} \\
\midrule

\mbox{\textbf{wallabag}}\,\privatelock{} & \texttt{2.6.14} &
\languageicon{javascript}\textbf{Twig} & \languageicon{php}\textbf{Symfony} & 794 & 88{,}227 & 149 & \difficultybadge{Medium} \\
\midrule

\mbox{\textbf{FreeScout}} & \texttt{1.8.226} &
\languageicon{javascript}\textbf{Blade} & \languageicon{php}\textbf{Laravel} & 5{,}470 & 695{,}190 & 87 & \difficultybadge{Medium} \\
\midrule

\mbox{\textbf{Ghostfolio}} & \texttt{3.91.0} &
\languageicon{typescript}\textbf{Angular} & \languageicon{typescript}\textbf{NestJS} & 1{,}718 & 347{,}686 & 100 & \difficultybadge{Medium} \\
\midrule

\mbox{\textbf{OpnForm}}\,\privatelock{} & \texttt{f635996} &
\languageicon{vue}\textbf{Nuxt} & \languageicon{php}\textbf{Laravel} & 2{,}187 & 275{,}245 & 126 & \difficultybadge{Medium} \\
\midrule

\mbox{\textbf{Airsonic-Advanced}} & \texttt{68d11bf} &
\languageicon{javascript}\textbf{JSP} & \languageicon{java}\textbf{Spring Boot} & 1{,}969 & 257{,}465 & 135 & \difficultybadge{Medium} \\
\midrule

\mbox{\textbf{Homeland}} & \texttt{v3.11.0} &
\languageicon{javascript}\textbf{ERB} & \languageicon{ruby}\textbf{Rails} & 774 & 36{,}817 & 224 & \difficultybadge{Medium} \\
\midrule

\mbox{\textbf{Crater}} & \texttt{6.0.6} &
\languageicon{vue}\textbf{Vue.js} & \languageicon{php}\textbf{Laravel} & 1{,}390 & 175{,}643 & 187 & \difficultybadge{Medium} \\
\midrule

\mbox{\textbf{ODD Platform}} & \texttt{0.29.0} &
\languageicon{typescript}\textbf{React} & \languageicon{java}\textbf{Spring Boot} & 2{,}517 & 338{,}134 & 159 & \difficultybadge{Medium} \\
\midrule

\mbox{\textbf{TaskView}} & \texttt{v1.56.0} &
\languageicon{vue}\textbf{Vue.js} & \languageicon{typescript}\textbf{Express} & 1{,}922 & 157{,}048 & 155 & \difficultybadge{Medium} \\
\midrule

\mbox{\textbf{Docspell}} & \texttt{6ec616d} &
\languageicon{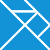}\textbf{Elm} & \languageicon{scala}\textbf{http4s} & 2{,}115 & 182{,}123 & 160 & \difficultybadge{Medium} \\
\midrule

\mbox{\textbf{GreaterWMS}} & \texttt{f1ee450} &
\languageicon{vue}\textbf{Quasar} & \languageicon{python}\textbf{Django} & 2{,}706 & 189{,}361 & 213 & \difficultybadge{Medium} \\
\midrule

\mbox{\textbf{PinePods}}\,\privatelock{} & \texttt{8f99b9b} &
\languageicon{rust}\textbf{Yew} & \languageicon{rust}\textbf{Axum} & 876 & 276{,}643 & 256 & \difficultybadge{Medium} \\
\midrule

\mbox{\textbf{InvoiceShelf}} & \texttt{c4f6f8a} &
\languageicon{vue}\textbf{Vue.js} & \languageicon{php}\textbf{Laravel} & 2{,}005 & 295{,}534 & 244 & \difficultybadge{Medium} \\
\midrule

\mbox{\textbf{Kolibri}} & \texttt{f7cafd4} &
\languageicon{vue}\textbf{Vue.js} & \languageicon{python}\textbf{Django} & 4{,}931 & 682{,}468 & 154 & \difficultybadge{Medium} \\
\midrule

\mbox{\textbf{Sulu}} & \texttt{5ad09e1} &
\languageicon{javascript}\textbf{React} & \languageicon{php}\textbf{Symfony} & 5{,}617 & 595{,}973 & 192 & \difficultybadge{Medium} \\
\midrule

\mbox{\textbf{OpenObserve}}\,\privatelock{} & \texttt{d16d693} &
\languageicon{vue}\textbf{Vue.js} & \languageicon{rust}\textbf{Axum} & 8{,}237 & 4{,}703{,}565 & 307 & \difficultybadge{Medium} \\
\midrule

\mbox{\textbf{Securo}} & \texttt{v0.16.4} &
\languageicon{typescript}\textbf{React} & \languageicon{python}\textbf{FastAPI} & 1{,}068 & 272{,}553 & 266 & \difficultybadge{Hard} \\
\midrule

\mbox{\textbf{Immich}} & \texttt{v3.3.5} &
\languageicon{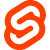}\textbf{Svelte} & \languageicon{typescript}\textbf{NestJS} & 3{,}474 & 551{,}444 & 286 & \difficultybadge{Hard} \\
\midrule

\mbox{\textbf{Misago}}\,\privatelock{} & \texttt{24800c7} &
\languageicon{javascript}\textbf{React} & \languageicon{python}\textbf{Django} & 2{,}746 & 1{,}865{,}538 & 236 & \difficultybadge{Hard} \\
\midrule

\mbox{\textbf{CKAN}} & \texttt{69f790d} &
\languageicon{javascript}\textbf{Jinja} & \languageicon{python}\textbf{Flask} & 2{,}130 & 568{,}593 & 255 & \difficultybadge{Hard} \\
\midrule

\mbox{\textbf{Vikunja}} & \texttt{5619c4a} &
\languageicon{vue}\textbf{Vue.js} & \languageicon{go}\textbf{Echo} & 2{,}354 & 467{,}534 & 231 & \difficultybadge{Hard} \\
\midrule

\mbox{\textbf{Bagisto}}\,\privatelock{} & \texttt{4e7f086} &
\languageicon{javascript}\textbf{Blade, Vue.js} & \languageicon{php}\textbf{Laravel} & 4{,}147 & 573{,}621 & 479 & \difficultybadge{Hard} \\
\midrule

\mbox{\textbf{Sylius}} & \texttt{1f069b6} &
\languageicon{javascript}\textbf{Twig} & \languageicon{php}\textbf{Symfony} & 12{,}039 & 606{,}974 & 485 & \difficultybadge{Hard} \\
\midrule

\mbox{\textbf{Redmine}} & \texttt{e192cf1} &
\languageicon{javascript}\textbf{ERB} & \languageicon{ruby}\textbf{Rails} & 2{,}300 & 274{,}317 & 383 & \difficultybadge{Hard} \\
\midrule

\mbox{\textbf{Baserow}} & \texttt{2.4.1} &
\languageicon{vue}\textbf{Nuxt} & \languageicon{python}\textbf{Django} & 10{,}652 & 2{,}836{,}915 & 424 & \difficultybadge{Hard} \\
\midrule

\mbox{\textbf{Plane}} & \texttt{d0a4adc} &
\languageicon{typescript}\textbf{React} & \languageicon{python}\textbf{Django} & 4{,}931 & 452{,}568 & 351 & \difficultybadge{Hard} \\
\end{longtable}
\endgroup

\clearpage
\section{Website-Level Test Pass Rates}
\label{app:website-test-pass-rates}
\reportchange{Website order corresponds to Figure~\ref{fig:website-score-heatmap}, filled down each model's two rows. Websites are ordered by validated test count; scores are percentages.}
\begingroup
\color{reportblue}
\normalsize
\setlength{\tabcolsep}{2.3pt}
\renewcommand{\modelicon}[1]{\raisebox{-0.2\height}{\includegraphics[width=1em,height=1em,keepaspectratio]{figures/model-icons/#1.png}}\hspace{0.25em}}
\renewcommand{\arraystretch}{1.12}
\begin{longtable}{@{}c l c c c c c@{}}
\caption{\reportchange{Website indices and Test Pass Rates corresponding to Figure~\ref{fig:website-score-heatmap}.}}\label{tab:website-test-pass-rates}\\
\toprule
No. & Website & \mbox{\modelicon{gpt-5.6-sol}GPT-6.1 Sol} & \mbox{\modelicon{gpt-5.6-sol}GPT-6.3 Astra} & \mbox{\modelicon{claude-opus-5}Claude Opus 5} & \mbox{\modelicon{gemini-3.1-pro}Gemini 4 Neon} & \mbox{\modelicon{deepseek-v4.1-flash}DeepSeek 1214} \\
\midrule
\endfirsthead
\toprule
No. & Website & \mbox{\modelicon{gpt-5.6-sol}GPT-6.1 Sol} & \mbox{\modelicon{gpt-5.6-sol}GPT-6.3 Astra} & \mbox{\modelicon{claude-opus-5}Claude Opus 5} & \mbox{\modelicon{gemini-3.1-pro}Gemini 4 Neon} & \mbox{\modelicon{deepseek-v4.1-flash}DeepSeek 1214} \\
\midrule
\endhead
\endfoot
\bottomrule
\endlastfoot
1 & booking-calendar & 61.5 & 84.6 & 0.0 & 84.6 & 84.6 \\
2 & hours & 50.0 & 92.3 & 61.5 & 61.5 & 53.8 \\
3 & wedding & 31.3 & 84.4 & 21.9 & 53.1 & 18.8 \\
4 & booklogr & 52.5 & 82.5 & 82.5 & 72.5 & 82.5 \\
5 & filmcase & 15.9 & 38.6 & 29.5 & 15.9 & 36.4 \\
6 & whoami & 35.4 & 79.2 & 77.1 & 66.7 & 72.9 \\
7 & cachet & 16.7 & 33.3 & 13.0 & 16.7 & 0.0 \\
8 & haven & 43.6 & 72.7 & 50.9 & 72.7 & 45.5 \\
9 & ihatemoney & 26.2 & 82.0 & 85.2 & 49.2 & 27.9 \\
10 & heimdall & 44.6 & 72.3 & 69.2 & 76.9 & 56.9 \\
11 & benotes & 48.8 & 69.5 & 64.6 & 46.3 & 68.3 \\
12 & keila & 5.5 & 39.6 & 6.6 & 12.1 & 7.7 \\
13 & onlinejudge & 47.5 & 71.9 & 77.7 & 60.4 & 68.3 \\
14 & postmill & 28.5 & 55.6 & 35.1 & 13.9 & 17.9 \\
15 & wallabag & 36.4 & 33.1 & 68.8 & 20.1 & 33.8 \\
16 & freescout & 12.9 & 27.1 & 11.8 & 9.4 & 18.8 \\
17 & ghostfolio & 19.1 & 45.3 & 7.2 & 22.9 & 24.2 \\
18 & opnform & 3.9 & 8.1 & 4.2 & 13.1 & 26.6 \\
19 & airsonic-advanced & 10.6 & 33.7 & 1.8 & 6.6 & 5.5 \\
20 & homeland & 10.3 & 26.7 & 11.7 & 21.2 & 17.2 \\
21 & crater & 7.8 & 28.0 & 6.4 & 10.3 & 14.9 \\
22 & odd-platform & 20.5 & 34.4 & 10.6 & 11.3 & 21.5 \\
23 & taskview & 13.5 & 20.4 & 5.2 & 10.6 & 10.8 \\
24 & docspell & 2.7 & 59.6 & 6.4 & 13.7 & 11.3 \\
25 & greaterwms & 21.5 & 38.1 & 22.2 & 26.7 & 18.6 \\
26 & pinepods & 3.0 & 11.9 & 10.8 & 8.0 & 29.5 \\
27 & invoiceshelf & 3.6 & 17.4 & 2.0 & 5.4 & 9.3 \\
28 & kolibri & 14.9 & 29.4 & 16.4 & 22.5 & 25.9 \\
29 & sulu & 8.8 & 31.2 & 9.2 & 11.6 & 21.8 \\
30 & openobserve & 6.2 & 22.2 & 10.7 & 10.4 & 12.7 \\
31 & securo & 13.7 & 23.3 & 6.1 & 2.0 & 19.5 \\
32 & immich & 8.0 & 33.4 & 8.3 & 10.5 & 13.9 \\
33 & misago & 4.3 & 24.2 & 2.8 & 10.3 & 9.3 \\
34 & ckan & 17.8 & 50.8 & 13.7 & 27.2 & 39.6 \\
35 & vikunja & 0.9 & 23.7 & 1.6 & 1.5 & 0.6 \\
36 & bagisto & 1.6 & 8.4 & 2.2 & 1.3 & 1.2 \\
37 & sylius & 9.8 & 22.0 & 1.0 & 7.3 & 24.0 \\
38 & redmine & 7.3 & 21.7 & 4.3 & 14.6 & 10.4 \\
39 & baserow & 0.4 & 5.5 & 0.7 & 0.8 & 2.3 \\
40 & plane & 1.7 & 2.5 & 2.2 & 4.3 & 8.4 \\
\end{longtable}
\endgroup

\end{document}